\documentclass{article}

\usepackage{microtype}
\usepackage{graphicx}
\usepackage{subfigure}
\usepackage{booktabs}
\usepackage{hyperref}
\usepackage{fancyhdr}
\usepackage{cite}
\usepackage{amsmath,amssymb,amsfonts}
\usepackage{algorithmic}
\usepackage{caption}
\usepackage{xcolor}
\usepackage{graphicx}
\usepackage{subcaption}
\usepackage{textcomp}
\usepackage{xcolor}
\usepackage{url}
\usepackage{adjustbox}
\usepackage{multirow}
\usepackage{enumitem}
\usepackage{bm}
\usepackage{setspace}
\usepackage{pifont}
\usepackage{xspace}
\usepackage{microtype}
\usepackage{ulem}
\usepackage{kotex}
\usepackage{booktabs}
\usepackage{comment}
\usepackage{array}
\usepackage{xurl}
\usepackage{booktabs}

\definecolor{aquamarine}{rgb}{0.5, 1.0, 0.83}
\definecolor{britishracinggreen}{rgb}{0.0, 0.26, 0.15}
\newcommand\inho[1]{ {\color{britishracinggreen}{#1}} }

\newcommand{\soman}{E-CMX\xspace}
\newcommand{\CXLHM}{CXL-HM\xspace}
\newcommand{\sysname}{CENT\$\xspace}

\usepackage[accepted]{mlsys2025}

\patchcmd{\printAffiliationsAndNotice}
  {Correspondence to:}
  {Emails:}
  {}
  {}

\makeatletter
\renewcommand{\Notice@String}{}
\makeatother

\mlsystitlerunning{CENTS: Cost-Efficient Token Serving at Scale}

\begin{document}

\twocolumn[
\mlsystitle{CENT\$: Cost-Efficient Token Serving at Scale}

\begin{mlsysauthorlist}
\mlsysauthor{Hakbeom Jang}{skhynix}
\mlsysauthor{Inho Song}{skhynix,vt}
\mlsysauthor{Younghun Min}{skhynix}
\mlsysauthor{Junki Park}{skhynix}
\mlsysauthor{Hoshik Kim}{skhynix}
\mlsysauthor{Sam H. Noh}{vt}
\mlsysauthor{Jongryool Kim}{skhynix}
\end{mlsysauthorlist}

\mlsysaffiliation{skhynix}{SK hynix}
\mlsysaffiliation{vt}{Virginia Tech}

\mlsyscorrespondingauthor{Hakbeom Jang}{hakbeom.jang@sk.com}
\mlsyscorrespondingauthor{Inho Song}{inho3.song@sk.com}
\mlsyscorrespondingauthor{Younghoon Min}{younghoon.min@sk.com}
\mlsyscorrespondingauthor{Junki Park}{junki1.park@sk.com}
\mlsyscorrespondingauthor{Hoshik Kim}{hoshik.kim@sk.com}
\mlsyscorrespondingauthor{Sam H. Noh}{samhnoh@vt.edu}
\mlsyscorrespondingauthor{Jongryool Kim}{jongryool.kim@sk.com}


\vskip 0.3in

\begin{abstract}
KV reuse reduces redundant computation in agentic LLM serving, but shifts the economic burden toward retaining and retrieving large amounts of context. DRAM-backed caches provide fast access at high capacity and power costs, while SSD-backed caches offer economical capacity but incur retrieval and host-side I/O overheads. We present \sysname{} (Cost-EfficieNt Token serving at Scale), a remote KV caching system that co-designs CXL-hybrid memory hardware and serving software for cost-efficient
token serving. Its key insight is to manage limited device DRAM as an explicit staging space whose lifecycle follows prefix retrieval and GPU transfer completion. By coordinating KV placement, device-side staging, and GPUDirect RDMA transfers, \sysname{} serves a terabyte-scale shared KV pool with a small DRAM footprint. 
Across the Opus~4.5 and Kimi-K2 coding-agent workloads and LMSYS-Chat-1M, \sysname{} retains 82.7\%, 95.2\%, and 75.5\% of DRAM-only throughput, respectively.
A more detailed comparison on the chat workload shows that \sysname{} achieves 1.70$\times$ and 2.04$\times$ higher throughput than optimized software-managed DRAM--SSD and SSD-backed caching, respectively.
\end{abstract}
]

\pagestyle{fancy}
\fancyfoot[C]{\thepage}
\thispagestyle{fancy}

\printAffiliationsAndNotice{}

\hypersetup{
  pdftitle={CENTS: Towards Cost-Efficient Token Serving at Scale},
  pdfauthor={}
}


\section{Introduction}
Agentic AI applications repeatedly invoke large language models (LLMs) with shared instructions, tool definitions, and growing interaction histories. Reusing the key/value (KV) states of previously processed prefixes avoids redundant prefill computation, reducing the latency and computational cost of subsequent requests. Coding agents illustrate this opportunity: NVIDIA reports cache-hit rates of 85--97\% for subsequent calls to the same worker~\cite{dhanani2026agentic}. Commercial prompt-caching services report latency benefits and offer discounted cache-hit pricing~\cite{anthropicTokenSaving,anthropicPromptCaching}. For serving providers, the economic benefit depends on whether the computation saved outweighs the cost of retaining and retrieving the corresponding KV state.

\begin{figure}[t]
\centering
\footnotesize
\includegraphics[width=\columnwidth]{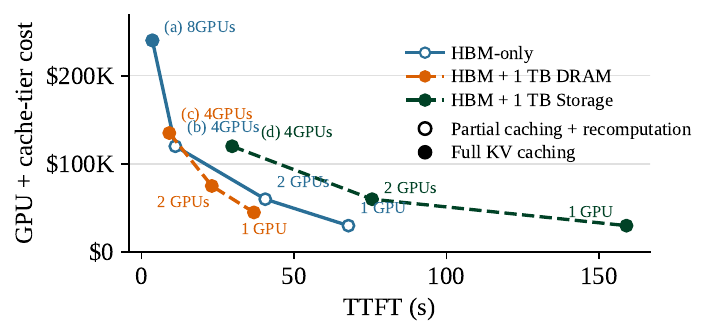}
\vspace{-0.8cm}
\caption{Estimated GPU and cache-media provisioning costs relative to TTFT for Qwen3-Coder.
At concurrency 500, the KV working set fits within the aggregate 1.13 TB of HBM across eight H200 GPUs. SSD configurations use four drives
(16 PCIe Gen5 lanes). Prices follow public
estimates 
(Table~\ref{tab:remote-tier-cost-power}).
} 
\vspace{-0.5cm}
\label{fig:kv-cost-latency}
\end{figure}

The benefits of KV reuse, however, depend on where cached state resides. GPU memory, typically implemented as high-bandwidth memory (HBM) in datacenter accelerators, provides fast access, but expanding cache capacity through additional GPUs couples retention capacity to expensive compute provisioning. 
Figure~\ref{fig:kv-cost-latency} depicts the cost--TTFT trade-off
for Qwen3-Coder on a coding-agent workload using H200 GPUs, each with 141GB of HBM,
and vLLM with 16-token blocks. 
Costs follow the components pricing in Table~\ref{tab:remote-tier-cost-power}, with capacity-dependent cache costs scaled from 1.5~TB to 1~TB.
The eight-GPU HBM-only configuration ((a): blue) retains the full reusable KV working set and achieves low time to first token (TTFT), but incurs high provisioning cost. Reducing the GPU count to four ((b): blue) lowers cost but limits cache capacity, requiring partial recomputation and increasing TTFT. A four-GPU configuration with additional host DRAM ((c): orange) can retain the same reusable KV working set as (a) at lower estimated provisioning cost, but with slightly higher TTFT, while improving latency over (b). Host DRAM therefore provides a useful capacity tier, but terabyte-scale provisioning remains costly and carries substantial power requirements. Furthermore, its expansion is constrained by memory channels and DIMM slots and can require additional sockets or hosts. The four-GPU SSD-backed configuration ((d): green) also retains the full reusable KV working set at lower cost than (c), but incurs higher TTFT. SSD retrieval latency can limit the benefits of reuse, particularly for small KV block accesses.

These trade-offs motivate a shared KV tier that combines economical retention with efficient retrieval and that allows capacity to scale independently of serving workers.

A remote shared tier addresses these scaling limits by moving KV capacity to dedicated infrastructure through disaggregated KV pooling, which reduces duplicate caching and allow workers to share otherwise stranded capacity. Industry efforts reflect this direction: SK hynix and Micron are exploring CXL-based memory pools and memory racks, while NVIDIA's CMX platform and its storage ecosystem pursue shared context storage for inference~\cite{skhynix2026MemoryRack,micron2026MemoryTiers,nvidia2026ContextStorage}. However, disaggregation does not eliminate the underlying media trade-off: large DRAM pools remain costly and power-intensive, while SSD-backed pools require retrieval and staging. In software-managed DRAM--SSD tiers, host CPUs submit storage I/O, process completions, and manage staging buffers before remote transfers. Frameworks such as SPDK use CPU polling to achieve low I/O latency~\cite{spdkInterruptMode}. Mooncake's SSD-offload path, for example, stages SSD-resident objects in DRAM and returns their staging addresses before transfer~\cite{mooncakeSSDOffload}.

This paper considers CXL-hybrid memory (\CXLHM{}), which combines SSD-backed capacity with a small amount of device DRAM, as an alternative substrate for this shared tier.
\CXLHM{} exposes the entire SSD capacity through a memory interface by using device DRAM as a staging buffer~\cite{jang2026itmeinferencetieredmemory,samsung_cmmh_hotstorage}.
Backend I/O and SSD-to-DRAM staging are handled internally and transparently to the host, allowing the host to access objects through their memory addresses without separately resolving temporary staging-buffer addresses.
Thus, ideally, all host-side I/O processing and staging coordination, aside from simple global KV lookup and data movement coordination, can be eliminated.
In reality, however, realizing these benefits with limited DRAM requires coordination beyond conventional reactive caching.
The key is a software layer that manages device DRAM as KV staging space, aligning staging lifetimes with prefix retrieval and GPU transfer completion.

To this end, we
present \sysname{} (Cost-EfficieNt Token serving at Scale), a remote KV caching system that co-designs \CXLHM{} hardware and serving software for  
cost-efficient token serving. \sysname{} places \CXLHM{} devices in a shared cache tier and delivers cached KV state to serving GPUs through GPUDirect RDMA. \sysname{} jointly manages KV allocation, mapping, and placement across SSD and DRAM internal to \CXLHM, while coordinating device-side data movement with network transfers into GPU memory. The hardware exposes the control and feedback needed to manage staging resources, while the software uses workload knowledge to organize accesses and transfers efficiently. Together, these mechanisms allow a small DRAM staging space to support a terabyte-scale KV pool, balancing serving performance and provisioning cost.

We evaluate \sysname{} on coding-agent workloads using eight H200 GPUs across four serving nodes connected by a 400~Gbps network, and on LMSYS-Chat-1M using four GPUs. Across the Opus~4.5, Kimi-K2, and LMSYS-Chat-1M workloads, \sysname{} achieves 82.7\%, 95.2\%, and 75.5\% of DRAM-only caching throughput, respectively, while reducing estimated remote-pool provisioning cost by approximately 71.4\%.

Our contributions in this paper are threefold:
(1) to our knowledge, the first use of real \CXLHM{} hardware
for shared KV caching in LLM inference serving, together with
a systematic study of its capabilities and limitations;
(2) a hardware--software interface that coordinates KV retrieval
and staging space reclamation for efficient DRAM use; and
(3) a comprehensive evaluation of the resulting cost and
performance trade-offs.

\section{Motivation}

\color{black}
\subsection{Capacity and Retrieval Demands of KV Caching}

\label{sec:motivation-capacity}
\begin{figure*}[t]
\centering
\includegraphics[width=0.98\textwidth]{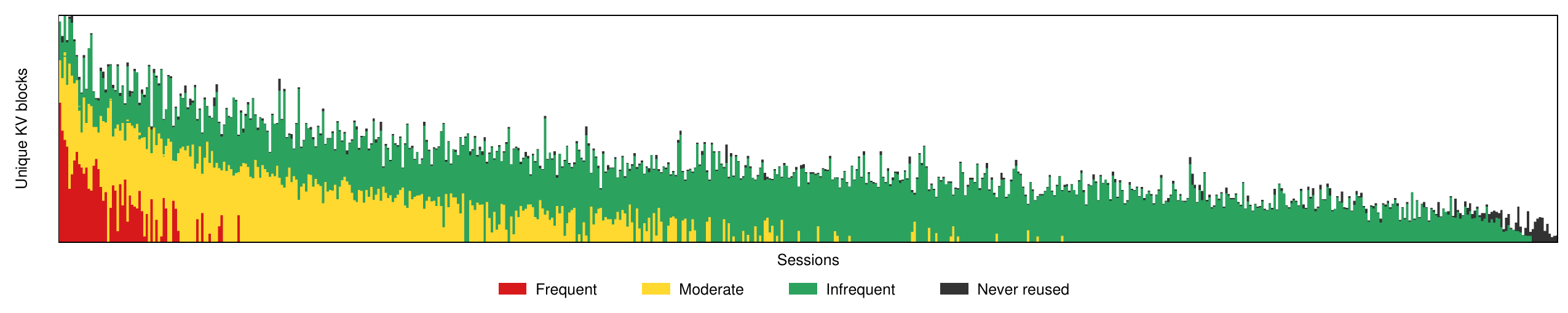}
\vspace{-0.5cm}
\caption{KV cache reuse across 626 Opus~4.5 agent sessions.
Sessions are ordered by aggregate cached-equivalent hits, and
unique KV hashes within each session are ordered by first
appearance. 
Colors distinguish frequent, moderate, infrequent, and never reused blocks.
}
\vspace{-0.7cm}
\label{fig:prefix_heatmap_opus}
\end{figure*}

Agentic workloads require retaining substantial KV state to
preserve reuse across successive LLM invocations. Coding agents,
for example, repeatedly extend their contexts with source code,
tool outputs, and interaction histories while reusing previously
processed prefixes. Across multiple sessions, these growing and
diverging prefixes create a large aggregate KV footprint ~\cite{syfi_tracelab, kvcache_in_wild}.
Retaining these states 
competes with model weights,
active requests, and runtime buffers for GPU memory, limiting the capacity
available for reuse across requests.

To characterize this demand, we analyze KV reuse across
626 Opus~4.5 agent sessions~\cite{swe-opus4.5}.
Figure~\ref{fig:prefix_heatmap_opus} visualizes the distribution
of reuse across sessions and unique KV hashes. Sessions are
ordered by aggregate cached-equivalent hits, and hashes within
each session are ordered by first appearance. 
We classify reused KV states as frequent, moderate, or infrequent according to their observed reuse counts, with approximately 50, 30, and 10 reuses on average, respectively.
Completed blocks with no observed reuse are shown separately in black.
The figure shows multiple reuse classes within individual
sessions and different mixtures across sessions, motivating
an examination of both the capacity occupied by these classes
and their contribution to retrieval demand.

Table~\ref{tab:agentic-kv-demand} summarizes the KV footprint and
retrieval volume for the three reuse classes.
Footprint denotes the aggregate unique KV state in
the analyzed classes over the trace, while retrieval volume captures the cumulative
bytes associated with observed reuse.


\begin{table}[t]
\centering
\footnotesize
\caption{KV footprint and retrieval volume across
626 Opus~4.5 agent sessions. Parentheses indicate shares of
the respective totals.}
\label{tab:agentic-kv-demand}
\footnotesize
\setlength{\tabcolsep}{3pt}
\begin{tabular}{lrr}
\hline
\textbf{KV reuse class}
& \textbf{Footprint (GB)}
& \textbf{Retrieval (GB)} \\
\hline
Frequent
& 67.71 (5.3\%)
& 3,696.6 (14.3\%) \\
Moderate
& 355.47 (28.0\%)
& 11,218.6 (43.3\%) \\
Infrequent
& 846.25 (66.7\%)
& 10,980.0 (42.4\%) \\
\hline
\textbf{Total}
& \textbf{1,269.43}
& \textbf{25,895.2} \\
\hline
\end{tabular}
\vspace{-0.4cm}
\end{table}

The reported footprint totals 1,269.43~GB, illustrating the
terabyte-scale amount of reusable state represented in these
sessions. 
The capacity demand extends well beyond the most frequently
reused KV state. The frequent-reuse class occupies only
67.71~GB and accounts for 14.3\% of retrieval volume.
The moderate- and infrequent-reuse classes together occupy
1,201.72~GB, or 94.7\% of the footprint, while contributing
85.7\% of the retrieval volume. The infrequent-reuse class
alone contributes 42.4\% of the retrieval volume from 846.25~GB
of retained state. Thus, substantial retrieval demand is spread
across a broad KV footprint: the large capacity requirement
reflects reusable data, not merely an accumulation of state
that is never accessed again.

These observations motivate a large shared KV tier beyond GPU memory. A remote pool allows retention capacity to scale
independently of GPU provisioning and makes that capacity
accessible to multiple serving workers. Pooling also provides
an opportunity to reduce duplicate retention and accommodate
uneven capacity demand across workers. Crucially, this tier
must support both economical retention and efficient retrieval.
The substantial reuse associated with moderate- and
infrequent-reuse KV states means that capacity alone is
insufficient: when these states reside remotely, retrieving
them efficiently is essential to realizing the benefits of
avoided prefill recomputation. 




\subsection{Cost and Retrieval Trade-offs in Remote KV Tiers}
\label{sec:motivation-remote-tiers}

The large reusable footprint and substantial retrieval demand
identified in Section~\ref{sec:motivation-capacity} impose two
requirements on a remote KV tier: economical retention and
efficient delivery to serving GPUs. 
In this respect, we now discuss various forms of remote KV tiers.
Table~\ref{tab:remote-tier-cost-power} shows the costs
of components of the configurations that are discussed below, based on the experiment setting used for our evaluations in Section~\ref{sec:evaluation}.
\vspace{-0.2cm}
\paragraph{Remote DRAM: efficient retrieval, expensive capacity.}
DRAM-backed pools retain KV states in memory, allowing workers
to retrieve them without an intervening storage read.
CXL memory devices provide
another way to expand DRAM capacity beyond local DIMM
channels~\cite{skhynixcmm}. However, pooling and CXL connectivity
do not eliminate the cost of the DRAM that stores the KV states.
Large DRAM pools remain expensive and power intensive. 


\begin{table}[t]
\centering
\caption{Component costs of experimental settings used. }
\label{tab:remote-tier-cost-power}
\footnotesize
\setlength{\tabcolsep}{3pt}
\renewcommand{\arraystretch}{1.22}
\begin{tabular}{@{}llrrr@{}}
\toprule
\textbf{Tier} & \textbf{Configuration} & \textbf{Cost} \\
\midrule
DRAM &  $24^*\times64$~GB & \$108K\\
SSD & $4\times2$~TB & \$2.72K \\
\CXLHM & $4\times32$~GB + $4\times2$~TB & \$10.98K$+4C_d$ \\
\bottomrule
\end{tabular}
\par\vspace{2pt}
\begin{minipage}{\columnwidth}
\scriptsize
Component estimates~\cite{serversupply-hynix-DDR564G,samsung9100pro2tb};
$C_d$: device cost excluding DRAM/SSDs. 24 DIMMs*: Single server DIMM slot limit.
\end{minipage}
\vspace{-0.7cm}
\end{table}



\begin{figure}[t]
\centering
\footnotesize
\includegraphics[width=\columnwidth]{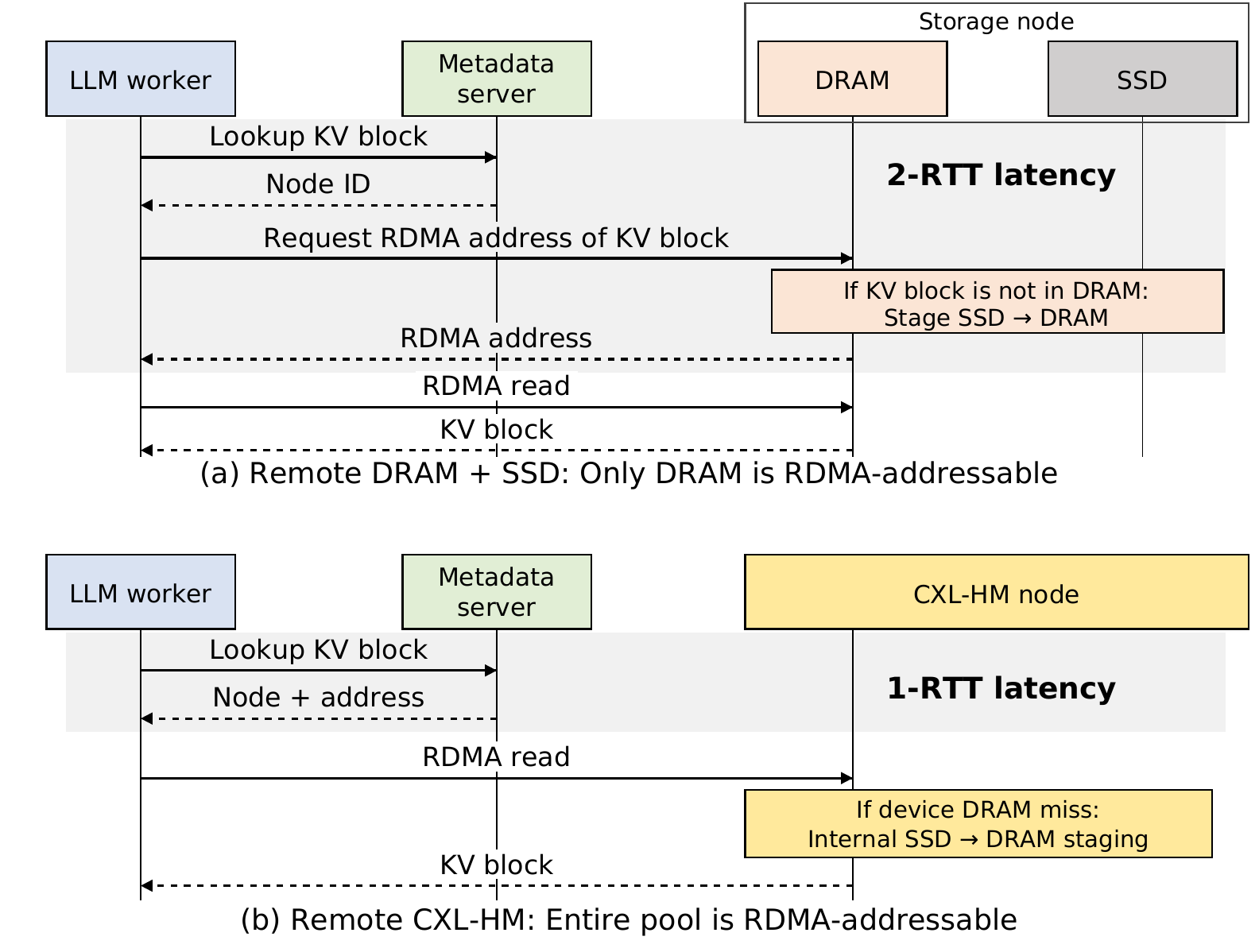}
\caption{Remote KV retrieval through (a) storage node
and (b) \CXLHM node. 
}
\vspace{-0.8cm}
\label{fig:remote-tier-paths}
\end{figure}

\paragraph{SSD-backed tiers: inexpensive retention, additional retrieval work.}
SSD-backed tiers, realized as remote storage server nodes, substantially reduce capacity cost.
In this design, only the storage node’s DRAM buffers are RDMA-addressable and the SSD-resident KV blocks must first be staged into these buffers before retrieval.
Figure~\ref{fig:remote-tier-paths}(a) illustrates how the
pull-based design of these systems are typically deployed in real life~\cite{wang-cxl-realworld-arxiv24}.
To acquire the needed block, 
the worker first queries the metadata server to locate the storage node, then asks the storage node for the RDMA address of the KV block.
If the block is already in the storage node DRAM, the node returns its address directly. 
Otherwise, it reads the block from SSD into DRAM before returning the address. 
The worker then issues an RDMA read using this address to retrieve the KV block~\cite{mooncakeSSDOffload}.
%

The illustrated design therefore requires two dependent control round trips, metadata lookup followed by RDMA-address resolution, before the RDMA read. For an SSD-resident block, the latter
also waits for storage I/O and staging. The 2-RTT annotation in
Figure~\ref{fig:remote-tier-paths}(a) counts only these control
exchanges.
The storage node must also manage storage submissions, completions, and staging
buffers. 




\paragraph{\CXLHM: device-managed staging behind a memory interface.}
Recall that the \CXLHM memory interface exposes the entire SSD capacity through transparent interaction with the limited internal DRAM cache~\cite{zeng2025cmmh}, while the device internally handles SSD I/O and staging into device DRAM.
Similarly realized as a storage node\footnote{To distinguish this node from others, hereafter, we refer to these nodes as \CXLHM nodes.} with locally attached \CXLHM{} devices, the node
registers the memory space of the devices for RDMA access by serving workers.



Workers therefore only need RDMA connectivity rather than direct attachment to a CXL fabric.
As shown in Figure~\ref{fig:remote-tier-paths}(b), the metadata server returns the node identifier and a stable device-backed RDMA address, which the worker uses to issue an RDMA read.
If the data is DRAM-resident, the reply comes back at DRAM speed, while if SSD-resident, the device performs SSD-to-DRAM staging internally before returning the KV data.


The opportunity for \CXLHM is evident from 
Figure~\ref{fig:kv-cost-latency} and 
Table~\ref{tab:remote-tier-cost-power}.
Point (c) in Figure~\ref{fig:kv-cost-latency} shows that with enough DRAM it can achieve performance close to point (a), a costly configuration that employs over 1~TB of HBM.
Table~\ref{tab:remote-tier-cost-power} shows that the \CXLHM{} configuration exposes 8~TB of memory address using only 128~GB of staging DRAM at a cost that is roughly one-tenth of the 2~TB DRAM tier.

The \textbf{challenge} is then, how to expose the entire 8~TB memory address at DRAM performance with only 128~GB device DRAM.
That is, how we can manage the limited device DRAM so that, ideally, all RDMA requests can be serviced from this DRAM.
This requires careful coordination between the host and the \CXLHM devices such that internal staging via prefetching, the consumption of the staged data, and the KV retrieval from the serving stack interact in harmony.
We realize this in \sysname, which we describe next.

\color{black}
\vspace{-0.3cm}
\section{System Architecture}
\label{sec:architecture}

\subsection{System Overview}
\label{sec:system-overview}

\begin{figure}[t]
\centering
\includegraphics[width=\columnwidth]{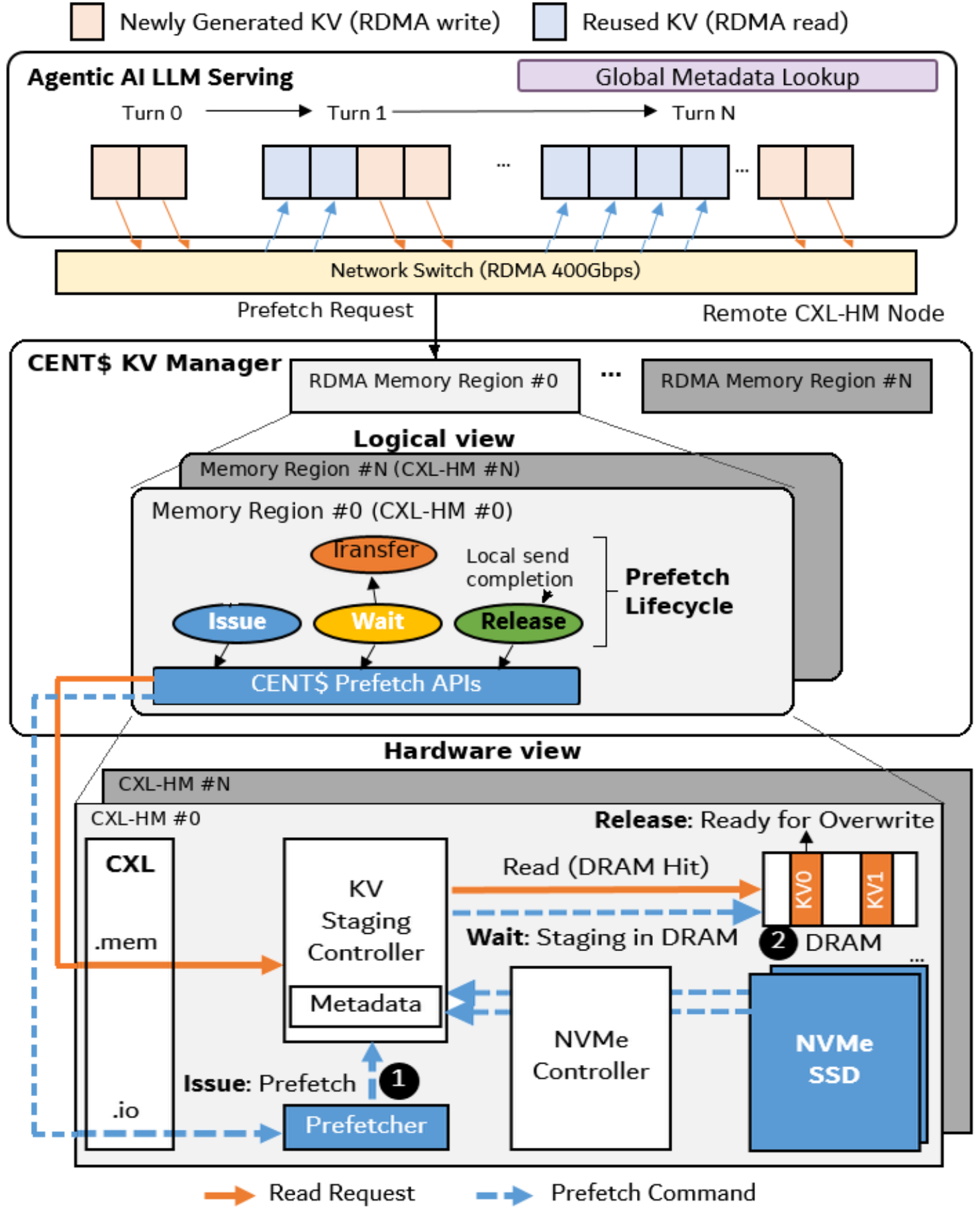}
\caption{
Hardware–software coordination in \sysname{} through the issue–wait–transfer–release lifecycle. Each \CXLHM device is exposed as an RDMA memory region (MR) in the logical view; the hardware view shows its internal staging and data paths.}
\vspace{-0.5cm}
\label{fig:proposed_arch}
\end{figure}

\sysname{} is a remote KV caching system that co-designs serving
software and \CXLHM hardware to support a large shared KV pool
with limited DRAM. 
As shown in Figure~\ref{fig:proposed_arch}, \sysname{} retains
reusable KV blocks in \CXLHM devices, of which there can be many in a single storage node.
CXL connects the \CXLHM devices locally within the \CXLHM node.
Serving workers, connected to the node through the network, exchange KV data with these nodes through GPUDirect RDMA, bypassing host DRAM staging on the workers.
This architecture reduces the need for large per-worker host DRAM KV caches and allows shared retention capacity to scale independently of serving compute.

As mentioned earlier, the challenge is to manage the limited DRAM capacity of the \CXLHM device so that all, or at least most, RDMA requests can be served directly from device DRAM.
The key to achieving this is to prefetch the required blocks into device DRAM before they are requested.
Thus, \sysname{} is designed around prefetching.
In the following sections, we describe \sysname{} by answering the following questions: 
\textbf{\textit{
Can we know which blocks to prefetch, that is, fetch those blocks that will be needed, in advance (Section~\ref{sec:prefix-demand})?}} If so, \textbf{\textit{how should this be communicated to the \CXLHM device (Section~\ref{sec:prefetch-interface})?}} Given this information and the limit DRAM capacity within the device, \textbf{\textit{how should the DRAM be managed (Section~\ref{sec:staging-management})?}}








\vspace{-0.3cm}
\subsection{Identifying Upcoming KV Demand}
\label{sec:prefix-demand}

LLM serving engines such as vLLM~\cite{kwon2023vllm} and SGLang~\cite{sglang_radixattention} reuse KV states computed during previous prefill operations through prefix caching. 
Prefix matching identifies reusable KV blocks in the input prefix. In hierarchical caching systems, storage lookup additionally identifies reusable blocks beyond the GPU-resident prefix. For example, SGLang HiCache~\cite{sglangHiCache} uses prefix matching and storage lookup to prefetch reusable KV blocks into host memory. The blocks to retrieve are thus identified through lookup, while their logical prefix order is already determined by the input sequence.


\sysname{} uses this information to guide prefetching for known upcoming accesses. The matching result identifies the blocks to retrieve and their logical prefix order, enabling the device to preload the required data into its limited DRAM capacity. This application knowledge forms the basis for coordination with the \CXLHM{} device.

\vspace{-0.3cm}
\subsection{KV Manager and Device Coordination}
\label{sec:prefetch-interface}



Figure~\ref{fig:proposed_arch} illustrates how upcoming KV demand reaches the device. 
Each device's memory space is
registered as a separate RDMA memory region (MR), with KV blocks addressed by MR and offset.
The LLM serving engine supplies prefetch hints identifying
reusable remote blocks in prefix order. The LLM serving engine supplies prefetch hints identifying reusable remote blocks in prefix order. 
The KV Manager in the \CXLHM node identifies the devices retaining the blocks, translates these hints into prefetch commands, and issues the commands to the corresponding devices.
Upon receiving the command~(\ding{202}), the device-side prefetcher directs the staging controller to initiate SSD-to-DRAM movement~\cite{jang2026itmeinferencetieredmemory}. This division lets the serving stack specify what data will be needed while keeping backend I/O management within the \CXLHM node. 

Prefetch commands alone, however, do not provide enough control to manage limited staging space. The KV Manager must determine when requested data is ready and ensure that it remains resident throughout transfer. \sysname{} coordinates these requirements through an explicit \textit{issue-wait-transfer-release} lifecycle. 
Specifically, the manager \textit{issues} the staging and then, \textit{waits} for it to complete. At this point, the blocks are resident in device DRAM~(\ding{203}) and protected from replacement. The manager then initiates the \textit{transfer} of all associated blocks to the GPU. Upon completion of this transfer, the manager notifies the device to \textit{release} the protection of the staged blocks.
The lifecycle thus connects prefetch demand with data readiness and explicit control over DRAM residency.
Without this coordination, new prefetches can displace blocks before they reach the GPU, causing repeated SSD reads, while 
possibly retaining already transferred blocks, needlessly occupying space needed by subsequent requests. 

\subsection{Managing Limited Device DRAM}
\label{sec:staging-management}
\label{sec:coordinated-staging}

The aforementioned coordination allows \sysname{} to manage the device DRAM as a bounded staging window, controlling both the amount of admitted data and the lifetime of each allocation. We now discuss these in more detail.

\paragraph{Pipelined prefetching and GPU transfers.}
A request does not need its entire reusable KV prefix to reside in device DRAM at once. \sysname{} stages the prefix incrementally, transferring ready blocks to the GPU while prefetching subsequent blocks into other available staging space. Completed transfers release their space for the next portion of the prefix, forming a pipeline similar to double buffering.

Each request therefore requires staging space for a limited number of KV blocks at a time, rather than its full prefix. The KV Manager coordinates these pipelines across concurrent requests within a configurable device-DRAM staging budget. 
Pipelining SSD-to-DRAM staging with GPU delivery allows the small DRAM window to support retrieval of much larger prefixes.

\vspace{-0.3cm}
\paragraph{Server-push transfers for timely reclamation.}
\sysname{} uses server-push transfers to place data delivery and staging-space reclamation under the KV Manager's control. 
Before requesting retrieval, the worker reserves destination
buffers in GPU memory and sends their addresses and remote
access keys to the KV Manager using
\texttt{IBV\_WR\_SEND}~\cite{libibverbsPostSend},
ensuring that space is available for the incoming KV blocks.
Since the KV Manager observes staging readiness, it can initiate GPUDirect RDMA Writes directly into the worker's GPU buffers. 
This contrasts to worker-initiated RDMA Reads that
would require separate coordination to communicate readiness and determine when retrieval has completed.

After observing successful local send completions for all transfers referencing a reservation, 
the KV Manager immediately releases the associated DRAM space.
This improves performance as it does not require additional worker acknowledgment or waiting for GPU computation on the received data to finish.
Furthermore, by making the space immediately available for subsequent staging, the limited device DRAM can be used more effectively.
Note that release does not affect the SSD-backed KV blocks.
\color{black}
\vspace{-0.3cm}
\section{\sysname Implementation}



\begin{figure}[t]
\centering
\includegraphics[width=\columnwidth]{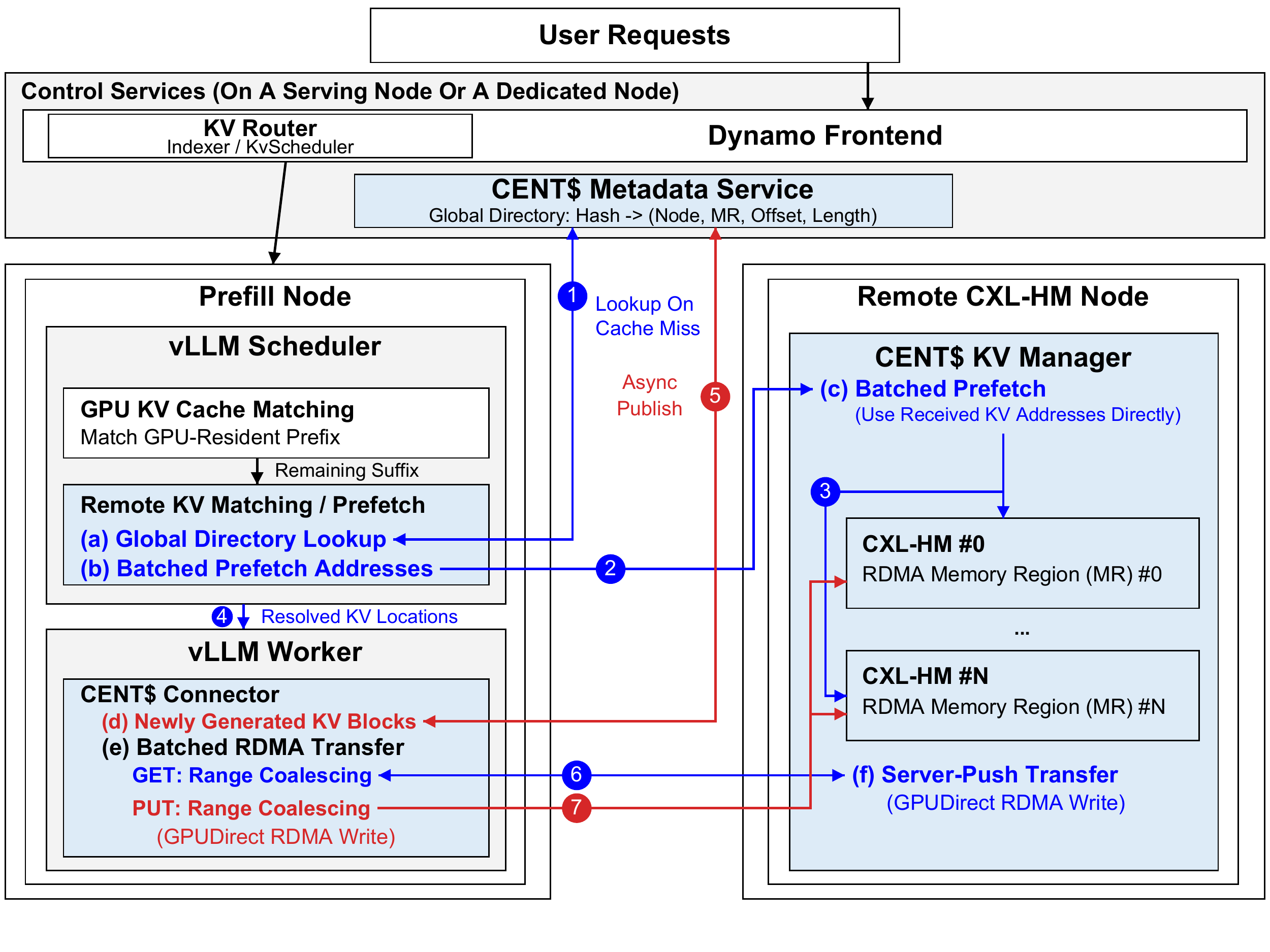}
\vspace{-0.8cm}
\caption{\sysname{} integration with Dynamo and vLLM.
Blue shaded boxes indicate \sysname{} additions.
Blue and red arrows indicate GET and PUT paths, respectively.
}
\vspace{-0.5cm}
\label{fig:serving-integration}
\end{figure}

\subsection{Serving-Stack Integration}
\label{sec:impl_serving}

We implement \sysname{} using Dynamo~1.3.1~\cite{dynamo} and vLLM~0.23.0~\cite{kwon2023vllm}
with real \CXLHM{} devices~\cite{xcenaPinMemory}.
Figure~\ref{fig:serving-integration} shows the integration, where light blue shaded boxes indicate the functionalities added for \sysname{}, and blue and red text and arrows indicate GET and PUT paths, respectively.

Let us now consider the GET path implementation in more detail.
In the Prefill Node, the vLLM Scheduler is extended such that if a prefix is not found in the GPU, the remote CXL node is checked.
This is done by querying the \sysname{} Metadata Service~(\ding{202}), which maintains a global directory that maps KV hashes to the remote locations, designated as (\CXLHM node, memory range (MR), offset, and length).
To expedite these queries, the scheduler also maintains a cache of this directory.
Upon receiving the resolved KV locations as replies from the \sysname{} Metadata Service~(\ding{202}), the scheduler sends the addresses to the vLLM worker~(\ding{205}) as well as to the remote \sysname KV Manager~(\ding{203}) in batched format as hints for prefetching.
The worker then, sends a GET request~(\ding{207}) along with designation of the address at which the requested blocks will be received.

\begin{figure}[t]
\centering
\includegraphics[width=\columnwidth]{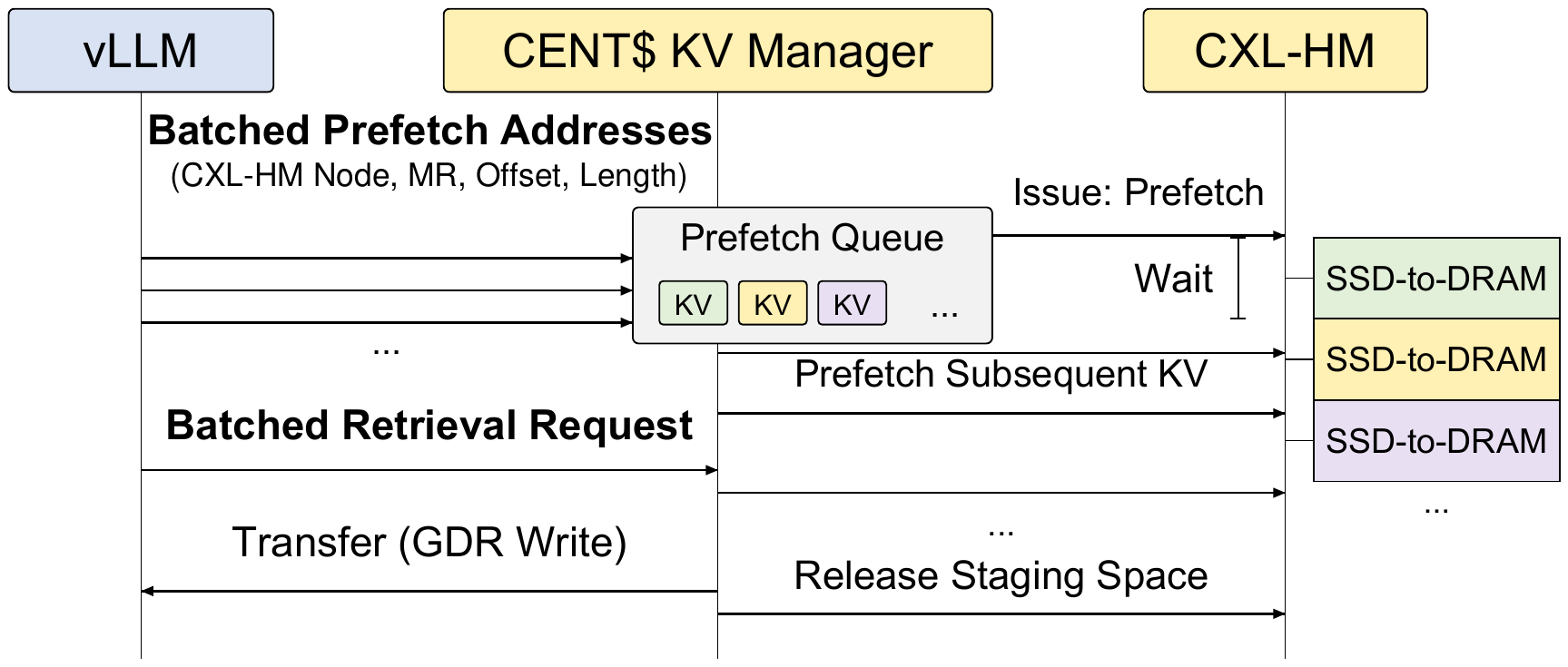}
\caption{Batched KV prefetching and RDMA transfers.
}
\vspace{-0.5cm}
\label{fig:lookup-transfer}
\end{figure}

Figure~\ref{fig:lookup-transfer} shows in more detail how the prefetch hints~(\ding{203}) and the transfer request~(\ding{207}) relate.
As prefetch addresses arrive at the \CXLHM node, they are placed in the Prefetch Queue, where the KV Manager, based on this Queue, instigates staging by issuing prefetch commands to the \CXLHM devices.
In the mean time, the transfer requests~(\ding{207}) are received by the Manager.
The Manager takes the blocks, which have been successfully prefetched and staged in DRAM, and pushes them to the addresses sent by the Connector in vLLM.
Immediately upon the push, the staging space is released for new blocks to be staged.
Note that the all data transfers between workers and \CXLHM nodes are batched by coalescing memory ranges for performance optimization.

Let us now consider PUT, which stores newly generated KV blocks in the \CXLHM node.
For this, the worker's \sysname{} Connector asynchronously requests to the Metadata Service~(\ding{206}) for the location at which the blocks should be stored.
Upon receiving the response~(\ding{206}), a PUT is requested to the \CXLHM node via GPUDirect RDMA Writes~(\ding{208}), resulting in the blocks being stored in the \CXLHM
devices.

\subsection{Staging Lifecycle Management}

The KV Manager implements the issue--wait--transfer--release
lifecycle through the device-memory management
interface~\cite{jang2026itmeinferencetieredmemory, xcenaPinMemory}.
For each admitted retrieval range, it reserves space within
the staging budget and requests data preparation, which
loads the data into DRAM if necessary and completes only
when the data is resident and protected from eviction.
Successful completion of data preparation therefore ensures
that the data is ready for transfer to the GPU. The manager
then submits GPUDirect RDMA Writes and releases the range
after observing successful local send completions for all
transfers referencing it. Releasing the range removes
residency protection and returns the reserved staging budget
without deleting the SSD-backed KV data.

The staging budget is configurable and defaults to 50\% of
device DRAM. The remaining capacity stays available for
device-managed caching, including buffering incoming KV
writes before SSD writeback. Budget accounting covers
both data preparation in progress and staged ranges awaiting
transfer completion across concurrent requests. When the
remaining budget is insufficient, the manager defers
additional data preparation requests until completed
transfers release their reservations.

\subsection{Discussion}
\paragraph{Topology-aware memory access and placement.}
Fully utilizing network bandwidth requires coordinating CXL memory access with NIC placement. In our measurements, accessing CXL memory through the system-RAM path achieved only about 75\% of the network line rate. 
Thus, instead, 
\sysname{} maps device memory through devdax for explicit management and groups CXL-HM devices with nearby NICs according to NUMA locality and aggregate bandwidth. KV placement balances traffic across devices while preserving contiguous ranges for batched transfers.

\paragraph{Fault handling.}
Failures such as node unavailability, connection loss, and
lookup or transfer timeouts are handled with bounded retries.
If retrieval still fails, the affected KV blocks are treated
as cache misses and recomputed.
Incomplete transfers are discarded and outstanding operations
are safely drained before GPU buffers are reused. Thus, detected failures in the \CXLHM{} pool may affect response latency but do not compromise inference correctness.
\color{black}

\section{Experimental Setup}
\label{sec:experimental-setup}






\noindent\textbf{Base system configuration.}
All configurations use a four-node testbed comprising Supermicro SYS-322 servers~\cite{supermicro_sys322}: two compute nodes, each equipped with four NVIDIA H200 GPUs, one memory and storage node, and one \CXLHM{} node. Each node has a 400~Gbps RDMA connection.
Prefill and decode are colocated on each worker.


\noindent\textbf{Baselines and their configurations}.
We compare \sysname{} against the following baselines, using
GPUDirect RDMA (GDR) for memory-based configurations and
GPUDirect Storage (GDS) for storage-based configurations:
\begin{itemize}[noitemsep,topsep=0pt,parsep=0pt,partopsep=0pt, leftmargin=*]
\item \textbf{Recomputation:}
Prefix caching is disabled.

\item \textbf{GPU Prefix Caching:}
Prefix caching is enabled.

\item \textbf{Remote DRAM (denoted R-DRAM):}
Retains reusable KV blocks in a disaggregated DRAM pool as supported by Mooncake~\cite{qin2025mooncake}.

\item \textbf{Remote SSD (denoted RN-SSD):}
Retains KV blocks on a shared NFS-over-RDMA file system backed by a server-side four SSD RAID0 array~\cite{supremeRaidGuide}.


\end{itemize}

The remote DRAM baseline provides 1.5~TB of KV capacity.
RN-SSD uses four Samsung 9100 PRO SSDs with 8~TB of aggregate capacity, while \sysname{} uses four \CXLHM{} devices~\cite{xcenaPinMemory}, each with one Samsung 9100 PRO SSD and 32~GB of DRAM, matching the RN-SSD baseline.


\noindent\textbf{Models and workloads.}
For coding-agent workloads, we replay traces from Opus~4.5~\cite{swe-opus4.5} and kimi-k2~\cite{yang2024sweagent} agent sessions using Qwen3-Coder-30B-A3B-Instruct~\cite{qwen3coder30b}.
The Opus~4.5 and kimi-k2 traces contain 16,446 and 24,687 requests, respectively, with an average of 10,516.70 and 18,116.50 input tokens and 213.42 and 175.81 output tokens per request. Their longest sessions span 109 and 224 turns.
We use a vLLM KV cache block size of 16 tokens across all experiments.
Each comparison uses identical workloads and serving parameters across configurations.

We additionally use multi-turn chat workloads from LMSYS-Chat-1M~\cite{zheng2024lmsyschat1m} with Llama-3.1-8B~\cite{grattafiori2024llama3herdmodels}.
We select 1,024 conversations with initial prompts of at least 3,000 characters and replay up to ten turns per conversation at a concurrency of 256.
To control output length and focus on the effects of CENT\$ on prefill performance, we limit each response to a single generated token~\cite{qin2025mooncake}.

\section{Evaluation}
\label{sec:evaluation}


\begin{figure}[t]
\centering
\includegraphics[width=\columnwidth]{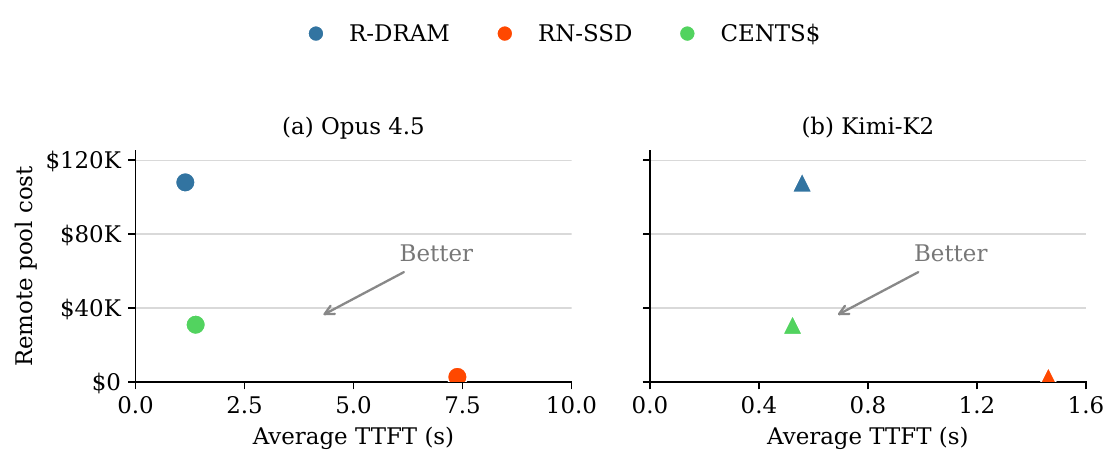}
\caption{Remote-pool provisioning cost versus average TTFT
for Opus~4.5 (left) and Kimi-K2 (right).
}
\label{fig:cost-energy}
\end{figure}




\begin{figure*}[t]
\centering
\includegraphics[width=\textwidth]{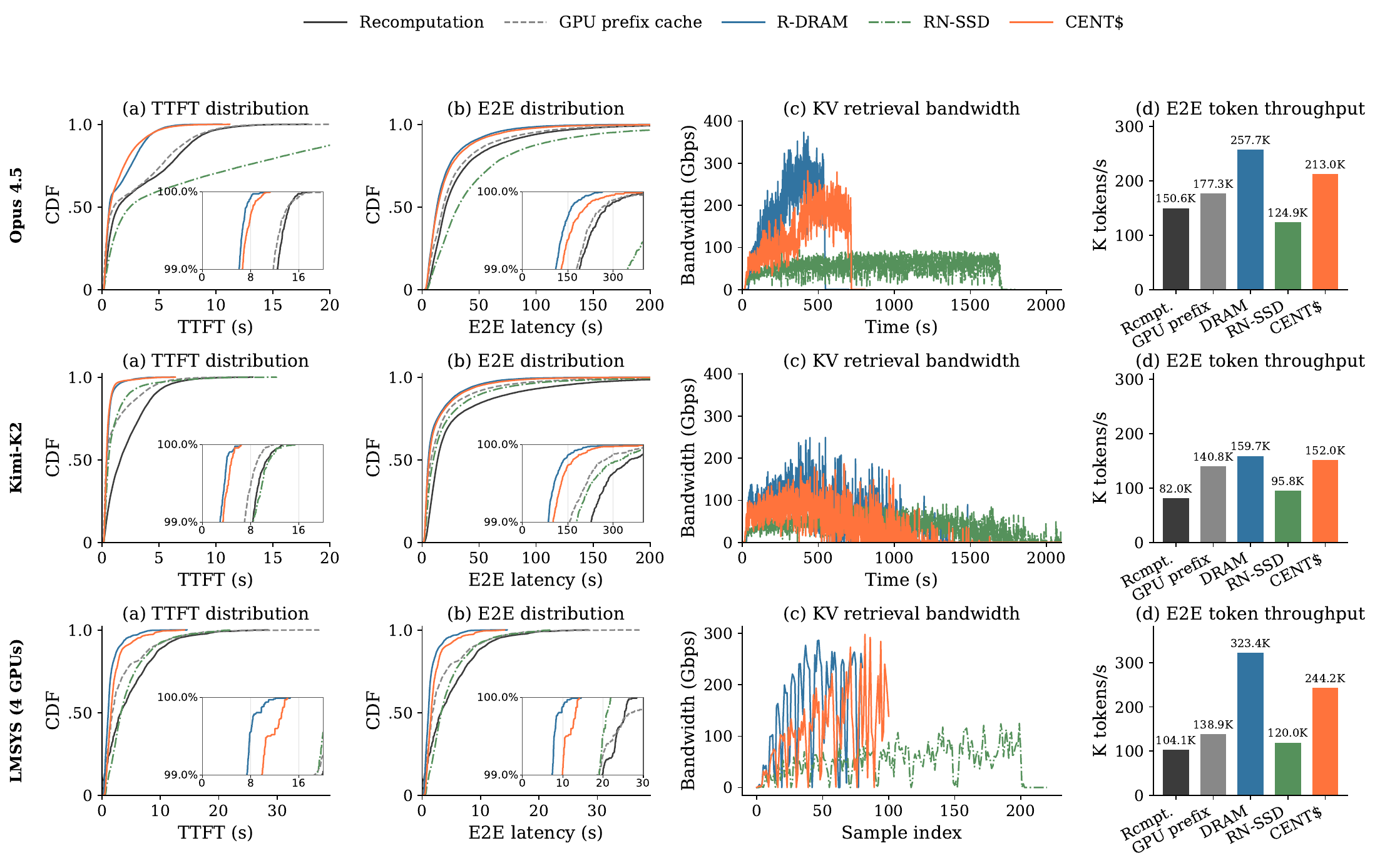}
\caption{Serving performance on Opus~4.5, Kimi-K2, and
LMSYS-Chat-1M workloads (top to bottom):
(a) TTFT CDF, (b) end-to-end latency CDF,
(c) KV retrieval bandwidth, and (d) Total token throughput. \inho{LMSys (c) x-label 'Sample index' $\rightarrow$ 'time' }
}
\label{fig:serving-performance}
\end{figure*}

\subsection{Overview: High-level Results}
Figure~\ref{fig:cost-energy} compares remote-pool provisioning
cost against average TTFT for Opus~4.5 (left) and Kimi-K2 (right).
Compared with R-DRAM, \sysname{} increases average TTFT
on Opus~4.5 by 20.77\%, while reducing it on Kimi-K2 by 6.20\%.

In contrast, the provisioning-cost savings exceed 70\%,
with costs dropping from \$108K to approximately \$31K
under the assumptions in Table~\ref{tab:remote-tier-cost-power}.
With GPU and HBM provisioning held fixed, these savings
come from the remote KV pool.
Including \$5K per CXL-HM controller, \sysname{} reduces
remote-pool component costs by 71.31\% relative to the
evaluated 1.5~TB R-DRAM pool while providing 8~TB of
SSD-backed capacity.
This comparison highlights the capacity--cost advantage
of SSD-backed KV retention while maintaining average TTFT
close to that of R-DRAM.

\noindent\textbf{\sysname{} vs.\ RN-SSD.}
Figure~\ref{fig:cost-energy} also illustrates a trade-off
between response latency and remote-pool provisioning cost.
Compared with RN-SSD, \sysname{} reduces average TTFT
by 86.61\% on Opus~4.5 and 64.20\% on Kimi-K2.
RN-SSD provides a lower-cost option, while \sysname{}
trades additional device DRAM and controller resources
for faster KV retrieval through coordinated staging.
\subsection{End-to-End Serving Performance}




\noindent\textbf{Serving latency.}
Figure~\ref{fig:serving-performance}(a)--(b) compares TTFT and
end-to-end latency across recomputation, GPU prefix caching,
R-DRAM, RN-SSD, and \sysname{} on the Opus~4.5, Kimi-K2,
and LMSYS-Chat-1M workloads.
Overall, \sysname{} achieves lower serving latency than the
other baselines except R-DRAM.
On Opus~4.5 and Kimi-K2, its p99 TTFT is 20.61\% and 16.90\%
higher than R-DRAM, respectively.
On LMSYS-Chat-1M, averaging the per-turn p99 TTFT values
across ten conversation turns, \sysname{} exhibits 27.32\%
higher TTFT than R-DRAM while reducing it by 44.06\%
compared with GPU prefix caching.
This latency trade-off accompanies the lower remote-pool cost
and higher incremental throughput per dollar discussed above.

\noindent\textbf{KV retrieval bandwidth.}
Figure~\ref{fig:serving-performance}(c) shows the bandwidth profiles of the remote KV tiers. On Opus~4.5, R-DRAM and \sysname{} exhibit higher bandwidth during the main retrieval phase than RN-SSD, whose traffic continues over a longer interval. On Kimi-K2, R-DRAM and \sysname{} exhibit more similar profiles, with traffic gradually declining over time. These measurements characterize the achieved retrieval rate under each workload; they reflect both the retrieval path's service capability and the demand generated by the serving engine.
On LMSYS-Chat-1M, \sysname{} achieves an average measured TX bandwidth of 109.26~Gbps, compared with 148.98~Gbps for R-DRAM and 49.40~Gbps for RN-SSD.

\noindent\textbf{Serving throughput.}
Figure~\ref{fig:serving-performance}(d) shows that \sysname{} improves token throughput over GPU prefix caching by 20.1\% on Opus~4.5 and 8.0\% on Kimi-K2, achieving 82.7\% and 95.2\% of R-DRAM throughput, respectively.
On LMSYS-Chat-1M, \sysname{} achieves 244.2K tokens/s, corresponding to 1.76$\times$ GPU-prefix-caching throughput and 75.5\% of R-DRAM throughput.
In contrast, RN-SSD falls below GPU prefix caching on both coding-agent workloads, achieving 124.9K and 95.8K tokens/s. This comparison shows that extending KV retention to a remote tier is not sufficient to improve serving performance: the retrieval overhead of the evaluated RN-SSD configuration can outweigh the benefit of avoiding recomputation.

\begin{figure*}[t]
\centering
\includegraphics[width=
\textwidth]{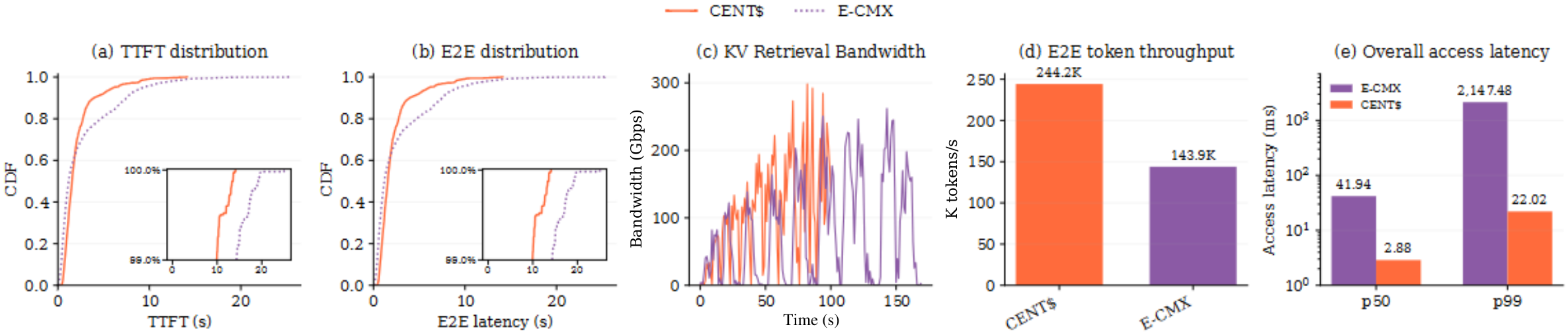}
\caption{TTFT, KV transfer bandwidth, and access latency of \sysname{} and \soman}
\label{fig:cents-ablation}
\end{figure*}

\noindent\textbf{Cost efficiency.}
We evaluate cost efficiency using the E2E token throughput results in Figure~\ref{fig:serving-performance}(d) and the remote-pool component costs in Table~\ref{tab:remote-tier-cost-power}. This metric divides the throughput gain over GPU prefix caching by the corresponding remote-pool cost, with GPU provisioning held fixed. Under the controller-cost assumption in Table~2, \sysname{} delivers approximately 1.55$\times$, 2.07$\times$, and 2.00$\times$ higher incremental throughput per dollar than R-DRAM on Opus~4.5, Kimi-K2, and LMSYS-Chat-1M, respectively. It achieves 82.7\%, 95.2\%, and 75.5\% of R-DRAM throughput on these workloads, respectively, 
at roughly one-tenth the cost of R-DRAM.

\noindent\textbf{Workload-dependent retrieval behavior.}
Opus~4.5 exhibits concentrated retrieval traffic, whereas Kimi-K2 shows a more extended retrieval period. Our analysis of the agent traces finds that Kimi issues more shell actions per task than Opus (51.84 versus 38.50) and less frequently groups multiple actions into one response (2.11\% versus 15.82\%)~\cite{swebench2026opus45,swebench2026kimi25}. These interaction patterns may contribute to differences in the timing and volume of KV retrieval demand across successive model calls. Prior work likewise highlights the relationship between tool-execution intervals and KV-state management~\cite{syfi_tracelab,yuan2026agentic}. The observed bandwidth profiles should therefore be interpreted in the context of workload demand, rather than as measurements of the retrieval path's maximum bandwidth.

These results show that \sysname{} improves tail latency and serving throughput over GPU prefix caching on coding-agent workloads while retaining KV data in SSD-backed capacity. LMSYS-Chat-1M exhibits a similar trend. The following analysis examines how device-DRAM management, batched transfers, and the address lookup path contribute to retrieval efficiency.

\subsection{Optimized Software-Managed DRAM--SSD}

While RN-SSD is a typical low-cost configuration used today, its performance is disappointing as seen above.
Efforts are being made to improve on this configuration through various means such as the use of DPUs~\cite{sun2025dpu,xsight_e1_dpu}.
In the following, we attempt to isolate the overhead of software-managed KV retrieval and compare such efforts  with \sysname{} in more detail. 
To do so, we devise \soman, an emulated shared DRAM--SSD pool configuration inspired by NVIDIA CMX~\cite{nvidia2026ContextStorage}.
For \soman, instead of a BlueField-4 DPU, which is a high-cost propriety hardware\footnote{We expect the DPU to be considerably more costly than device cost $C_d$ in Table~\ref{tab:remote-tier-cost-power}.}, we use the CPUs in storage node to handle metadata processing and SPDK with additional polling cores to maximize storage I/O performance.
\soman uses the same setting as RN-SSD with four Samsung 9100 PRO SSDs with 8~TB of aggregate capacity, but with an additional 128GB DRAM for caching and staging.
I/Os are striped across four SSDs to exploit their aggregate bandwidth, with the per-SSD access path tuned to saturate each drive. However, retrieval still requires two network round trips for address lookup and data transfer, as illustrated in Figure~\ref{fig:remote-tier-paths}.


For this analysis, we concentrate on the LMSYS-Chat-1M~\cite{zheng2024lmsyschat1m} with Llama-3.1-8B~\cite{grattafiori2024llama3herdmodels} as this workload allows more discrete analysis of the activities in the storage node.
Across this workload, the serving engine performs 964,470 KV block lookups. 
Figures~\ref{fig:cents-ablation}(a) and~(b) shows that \sysname{} and \soman stand separated in terms of TTFT and end-to-end performance after a threshold point.
This is because when the KV footprint is small at the early turns \soman performs comparably to \sysname{}.
However, we observe that with the lookup overhead increasingly delays retrieval, substantially increasing p99 TTFT. 
Although both systems achieve similar bandwidth during active transfers, \soman exhibits idle intervals between transfers due to lookup delays (Figure~\ref{fig:cents-ablation}(c)), reducing effective retrieval throughput.
These overheads along with the overhead at the serving engine (see below) negatively affect the token throughput as shown in Figure~\ref{fig:cents-ablation}(d).

Measurements at the serving engine (Figure~\ref{fig:remote-tier-paths}(a) vs (b)) in Figure~\ref{fig:cents-ablation}(e) further expose this overhead: \soman{}'s p50 and p99 access latencies reach 41.94~ms and 2,147.48~ms, respectively, compared with 2.88~ms and 22.02~ms for \sysname{}. These results indicate that maximizing SSD bandwidth alone is insufficient, and reducing address lookup overhead is important for sustaining retrieval throughput and controlling tail latency. Further implementation optimizations or larger KV blocks may reduce \soman{}'s lookup overhead, although increasing block size trades lower lookup overhead for coarser caching and transfer granularity.

\subsection{A Closer Look at \sysname{}}
\label{sec:closer-look}
For the detailed analysis of \sysname{}, we again use the multi-turn chat workloads from LMSYS-Chat-1M
with Llama-3.1-8B.

\subsubsection{Efficient DRAM Utilization.} 
\begin{figure}[t]
\centering
\includegraphics[width=\columnwidth]{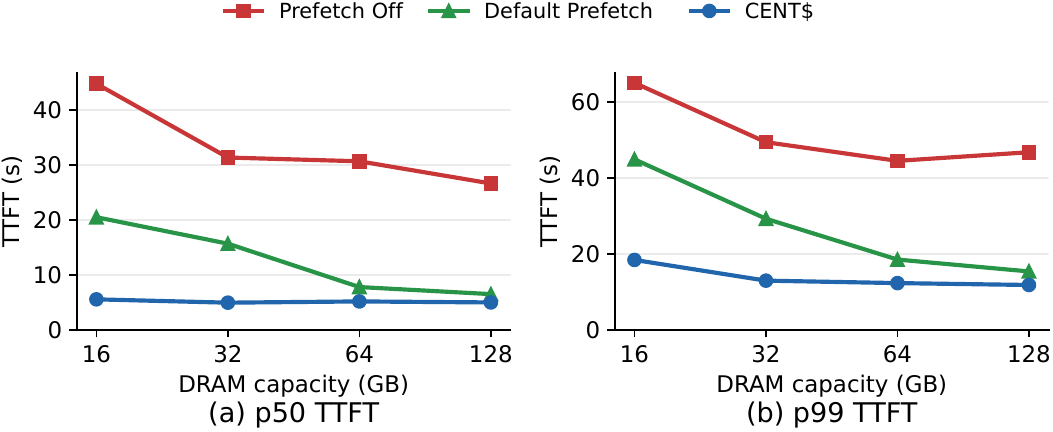}
\vspace{-0.8cm}
\caption{TTFT across device DRAM capacities.}
\label{fig:dram-capacity}
\end{figure}

Figure~\ref{fig:dram-capacity} shows p50 and p99 TTFT at the tenth conversation turn, which retrieves the largest amount of remote KV data among the evaluated turns.
We consider two other settings other than \sysname{}, prefetch turned off and the default prefetching of our device.
The default prefetch setting is void of the KV data lifecycle that the \sysname{} KV Manager administers as discussed in relation with Figure~\ref{fig:proposed_arch} in Section~\ref{sec:architecture} and simply prefetches based on the request addresses.
The results show that while default prefetching is sensitive to DRAM capacity, \sysname{} achieves similar TTFT with 32--128~GB of DRAM.
This shows that the data lifecycle based management is making judicious use of the limited device DRAM space.

\subsubsection{Impact of Batched Transfer}
\begin{figure}[t]
\centering
\includegraphics[width=\columnwidth]{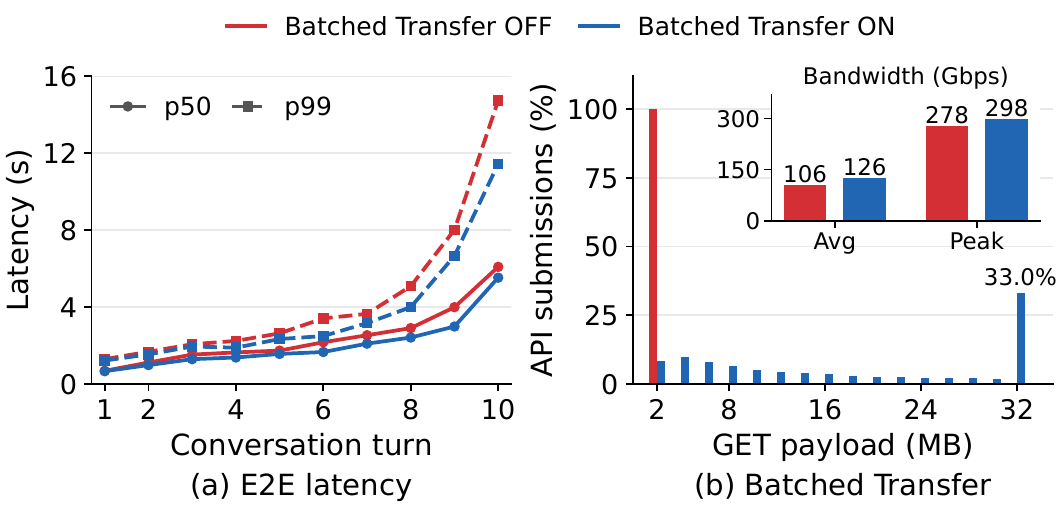}
\vspace{-0.8cm}
\caption{Latency and bandwidth with and without batching.}
\label{fig:batching}
\end{figure}

Figure~\ref{fig:batching}(a) shows that enabling batched transfer reduces p50 and p99 end-to-end latency by up to 25.2\% and 26.9\%, respectively.
Batched transfers amortize network and storage I/O overheads by combining small requests into larger transfers~\cite{cheng2025lmcache}. 
Recall that since \sysname{} exposes all remote KV blocks through memory addresses, these requests can be readily batched for direct transfer to GPU memory via GDR~\cite{qin2025mooncake}.  
Figure~\ref{fig:batching}(b) shows that the average retrieval bandwidth increases by 18.9\%, from 106 to 126~Gbps and the size distributions of the batched transfers.
For our experiments, we selected 32~MB as the maximum transfer size, as larger sizes yield negligible additional bandwidth gains, hence the peak at that point.
Whenever an asynchronous transfer worker has pending retrievals and available capacity for outstanding transfers, \sysname{} immediately submits a batch of up to 32~MB from the available KV blocks, without waiting for additional requests to fill the batch.


\color{black}

\section{Related Work}

\noindent\textbf{Hierarchical and Distributed KV Caching.}
LMCache supports KV caching across inference engines and storage backends with batched transfers and compute--I/O pipelining~\cite{cheng2025lmcache}. Mooncake combines distributed KV storage with cache-aware scheduling~\cite{qin2025mooncake}, while SGLang HiCache uses storage-hit information to prefetch KV data across GPU memory, host memory, and external storage~\cite{sglangHiCache}. \sysname{} builds on these principles to manage limited DRAM inside SSD-backed \CXLHM{} devices, coordinating prefix-directed prefetching, protected residency, and reclamation upon remote GPU transfer completion.

\noindent\textbf{CXL-Based Shared KV Memory.}
Beluga manages KV caches in a shared CPU--GPU memory pool connected through CXL switches~\cite{beluga_cxl_kvcache}. CXL-SpecKV combines CXL memory disaggregation with FPGA-assisted speculative prefetching and compression~\cite{liu2025cxlspeckv}. \sysname{} uses CXL locally within storage nodes and GPUDirect RDMA for remote KV retrieval, allowing shared SSD-backed capacity to scale without requiring serving workers to join a CXL fabric.

\noindent\textbf{Hybrid CXL Memory and Coordinated Staging.}
CMM-H exposes NAND-backed capacity through a memory interface with an internal DRAM cache~\cite{zeng2025cmmh}. ExPAND studies topology- and latency-aware device prefetching~\cite{oh2025expand}, while PipeCHX optimizes hybrid CXL memory controllers~\cite{chen2026pipechx}. LM-CXD specializes CXL-SSDs for prefix caching through chunk-aware management, movement-progress feedback, windowed prefetching with pinning, and layerwise compute--I/O pipelining~\cite{chung2026lmcxd}. \sysname{} targets a remote shared KV pool: its KV Manager coordinates staging across concurrent requests and releases reservations upon successful RDMA send completions without additional worker acknowledgments. Stable local mappings and contiguous retrieval ranges further reduce metadata and transfer overhead.

\section{Conclusion}
This paper presents \sysname{}, a workload-specialized \CXLHM{}
architecture for cost-efficient remote KV caching in multi-turn and
agentic LLM serving. \sysname{} combines SSD capacity with efficient
use of limited device-side DRAM to retain and retrieve reusable
prefixes. By coordinating prefix prefetching, staging residency,
and remote transfers, it protects latency-critical reads and
recycles staging space as transfers complete. Our evaluation shows
that \sysname{} approaches remote-DRAM serving throughput at
substantially lower remote-pool provisioning cost, demonstrating
the potential of SSD-backed \CXLHM{} for scalable and
cost-efficient LLM serving.



\bibliographystyle{mlsys2025}
\bibliography{paper}

@inproceedings{kwon2023vllm,
  title     = {Efficient Memory Management for Large Language Model Serving with {PagedAttention}},
  author    = {Kwon, Woosuk and Li, Zhuohan and Zhuang, Siyuan
               and Sheng, Ying and Zheng, Lianmin and Yu, Cody Hao
               and Gonzalez, Joseph E. and Zhang, Hao and Stoica, Ion},
  booktitle = {Proceedings of the 29th Symposium on Operating Systems Principles},
  series    = {SOSP '23},
  pages     = {611--626},
  year      = {2023},
  publisher = {Association for Computing Machinery},
  doi       = {10.1145/3600006.3613165},
  url       = {https://doi.org/10.1145/3600006.3613165}
}

@article{wang-cxl-realworld-arxiv24,
  author  = {Xi Wang and Jie Liu and Jianbo Wu and Shuangyan Yang and Jie Ren and Bhanu Shankar and Dong Li},
  title   = {Exploring and Evaluating Real-World CXL: Use Cases and System Adoption},
  journal = {arXiv preprint arXiv:2405.14209},
  year    = {2024}
}

@inproceedings{qin2025mooncake,
  author    = {Ruoyu Qin and Zheming Li and Weiran He and Jialei Cui and Feng Ren and Mingxing Zhang and Yongwei Wu and Weimin Zheng and Xinran Xu},
  title     = {Mooncake: Trading More Storage for Less Computation --- A KVCache-Centric Architecture for Serving LLM Chatbots},
  booktitle = {Proceedings of the USENIX Conference on File and Storage Technologies (FAST 25)},
  year      = {2025}
}

@article{cheng2025lmcache,
  author  = {Yihua Cheng and Yuhan Liu and Jiayi Yao and Yuwei An and Xiaokun Chen and Shaoting Feng and Yuyang Huang and Samuel Shen and Kuntai Du and Junchen Jiang},
  title   = {LMCache: An Efficient KV Cache Layer for Enterprise-Scale LLM Inference},
  journal = {arXiv preprint arXiv:2510.09665},
  year    = {2025}
}

@inproceedings{sun2025dpu,
  author = {Sun, Zilong and others},
  title = {Towards High-Performance and Energy-Efficient Storage with DPU-based JBOF},
  booktitle = {Proceedings of the 19th USENIX Symposium on Operating Systems Design and Implementation (OSDI)},
  year = {2025}
}

@misc{skhynixcmm,
  author = {{SK hynix}},
  title = {SK hynix CXL Memory Module},
  year  = {2024},
  note  = {Product documentation}
}

@misc{serversupply-hynix-DDR564G,
  title        = {{ SK Hynix HMCG94AHBRA 64GB DDR5 6400MT/s PC5-51200 ECC Registered RDIMM Memory Module}},
  author       = {{ServerSupply}},
  year         = {2026},
  howpublished = {ServerSupply product listing},
  note         = {Accessed: 2026-06-11; listed price example: \$4,500}, 
  url          = {https://www.serversupply.com/MEMORY/PC5-51200/64GB/HYNIX/HMCG94AHBRA_386559.html}
}

@misc{jang2026itmeinferencetieredmemory,
      title={ITME: Inference Tiered Memory Expansion with Disaggregated CXL-Hybrid Memories}, 
      author={Hakbeom Jang and Younghoon Min and Sunwoong Kim and Taeyoung Ahn and Hanyee Kim and Youngpyo Joo and Hoshik Kim and Jongryool Kim},
      year={2026},
      eprint={2606.12556},
      archivePrefix={arXiv},
      primaryClass={cs.DC},
      url={https://arxiv.org/abs/2606.12556}, 
}

@misc{supermicro_sys322,
  title        = {{Supermicro SYS-322GA-NR}},
  author       = {{Supermicro}},
  year         = {2026},
  howpublished = {\url{https://www.supermicro.com/en/products/system/iot/3u/sys-322ga-nr}},
}

@misc{xsight_e1_dpu,
  title        = {{Xsight Labs E-Series DPU}},
  author       = {{Xsight Labs}},
  year         = {2026},
  url          = {https://xsightlabs.com/dpu},
}

@inproceedings{kvcache_in_wild,
author = {Wang, Jiahao and Han, Jinbo and Wei, Xingda and Shen, Sijie and Zhang, Dingyan and Fang, Chenguang and Chen, Rong and Yu, Wenyuan and Chen, Haibo},
title = {KVCache cache in the wild: characterizing and optimizing KVCache cache at a large cloud provider},
year = {2025},
publisher = {USENIX Association},
address = {USA},
booktitle = {Proceedings of the 2025 USENIX Conference on Usenix Annual Technical Conference},
articleno = {28},
numpages = {18},
location = {Boston, MA, USA},
series = {USENIX ATC '25}
}

@misc{syfi_tracelab,
  title        = {{TraceLab: Characterizing Coding Agent Workloads for LLM Serving}},
  author       = {Zhu, Kan and Jacob, Mathew and Ma, Chenxi and Pan, Yi and Wang, Stephanie and Krishnamurthy, Arvind and Kasikci, Baris },
  howpublished = {\url{https://arxiv.org/html/2606.30560v2}},
year         = {2026},
}

@misc{yuan2026agentic,
  title         = {Agentic {AI} Workload Characteristics},
  author        = {Yichao Yuan and Ankita Nayak and Souvik Kundu
                   and Nishil Talati},
  year          = {2026},
  eprint        = {2605.26297},
  archivePrefix = {arXiv},
  primaryClass  = {cs.DC},
  url           = {https://arxiv.org/abs/2605.26297}
}

@misc{swebench2026opus45,
  author       = {{SWE-bench}},
  title        = {Claude 4.5 Opus (high): mini-SWE-agent Submission},
  year         = {2026},
  howpublished = {GitHub submission metadata and linked trajectories},
  url          = {https://github.com/SWE-bench/experiments/blob/main/evaluation/verified/20260217_mini-v2.0.0_claude-4-5-opus-high/metadata.yaml},
  note         = {Accessed October 29, 2026}
}

@misc{swebench2026kimi25,
  author       = {{SWE-bench}},
  title        = {Kimi K2.5 (high): mini-SWE-agent Submission},
  year         = {2026},
  howpublished = {GitHub submission metadata and linked trajectories},
  url          = {https://github.com/SWE-bench/experiments/blob/main/evaluation/verified/20260217_mini-v2.0.0_kimi-k2-5-high/metadata.yaml},
  note         = {Accessed October 29, 2026}
}

@misc{beluga_cxl_kvcache,
  title        = {{Beluga: A CXL-Based Memory Architecture for Scalable and Efficient LLM KVCache Management}},
  author       = {Yang, Xinjun and Hu, Qingda and Li, Junru and Li, Feifei and Zhou, Yuqi and Zhu, Yicong and Lin, Qiuru and Dai, Jian and Kong, Yang and Zhang, Jiayu and Xu, Guoqiang and Liu, Qiang},
  year         = {2025},
  howpublished = {\url{https://arxiv.org/abs/2511.20172}},
}

@misc{samsung_cmmh_hotstorage,
  title        = {{Revisiting Memory Hierarchies with CMM-H: Using Device-side Caching to Integrate DRAM and SSD for a Hybrid CXL Memory}},
  author       = {Sun, Gongjin},
  year         = {2025},
  url          = {https://www.hotstorage.org/2025/slides/Revisiting\%20Memory\%20Hierarchies\%20with\%20CMM-H.pdf},
}

@inproceedings{zheng2024lmsyschat1m,
  title     = {{LMSYS-Chat-1M}: A Large-Scale Real-World LLM Conversation Dataset},
  author    = {Zheng, Lianmin and Chiang, Wei-Lin and Sheng, Ying and Li, Tianle and Zhuang, Siyuan and Wu, Zhanghao and Zhuang, Yonghao and Li, Zhuohan and Lin, Zi and Xing, Eric P. and Gonzalez, Joseph E. and Stoica, Ion and Zhang, Hao},
  booktitle = {Proceedings of the International Conference on Learning Representations (ICLR 24)},
  year      = {2024}
}

@misc{dynamo,
  title        = {{NVIDIA Dynamo}: A Low-Latency Distributed Inference Framework for Scaling Reasoning AI Models},
  author       = {{NVIDIA}},
  year         = {2025},
  howpublished = {\url{https://developer.nvidia.com/blog/introducing-nvidia-dynamo-a-low-latency-distributed-inference-framework-for-scaling-reasoning-ai-models/}},
}

@article{zeng2025cmmh,
  author  = {Jianping Zeng and Shuyi Pei and Da Zhang and
             Yuchen Zhou and Amir Beygi and Xuebin Yao and
             Ramdas Kachare and Tong Zhang and Zongwang Li and
             Marie Nguyen and Rekha Pitchumani and Yang Soek Ki and
             Changhee Jung},
  title   = {Performance Characterizations and Usage Guidelines of
             Samsung {CXL} Memory Module Hybrid Prototype},
  journal = {arXiv preprint arXiv:2503.22017},
  year    = {2025}
}

@article{chen2026pipechx,
  author  = {Xingyu Chen and Fei Wang and Yuan Tian and Shan Zhao and
             Xiaoyong Xue and Xiaoyang Zeng},
  title   = {{PipeCHX}: A High-Bandwidth-Low-Latency Hybrid
             {CXL} Memory Controller},
  journal = {IEEE Transactions on Very Large Scale Integration
             (VLSI) Systems},
  volume  = {34},
  number  = {4},
  pages   = {1253--1266},
  year    = {2026},
  doi     = {10.1109/TVLSI.2026.3658749}
}

@article{oh2025expand,
  author  = {Dongsuk Oh and Miryeong Kwon and Jiseon Kim and
             Eunjee Na and Junseok Moon and Hyunkyu Choi and
             Seonghyeon Jang and Hanjin Choi and Hongjoo Jung and
             Sangwon Lee and Myoungsoo Jung},
  title   = {Compute Express Link Topology-Aware and
             Expander-Driven Prefetching:
             Unlocking Solid-State Drive Performance},
  journal = {IEEE Micro},
  volume  = {45},
  number  = {6},
  pages   = {36--45},
  year    = {2025},
  doi     = {10.1109/MM.2025.3574293}
}

@misc{dhanani2026agentic,
  author       = {Ishan Dhanani and Matej Kosec},
  title        = {Full-Stack Optimizations for Agentic Inference with {NVIDIA Dynamo}},
  year         = {2026},
  month        = apr,
  howpublished = {NVIDIA Technical Blog},
  url          = {https://developer.nvidia.com/blog/full-stack-optimizations-for-agentic-inference-with-nvidia-dynamo/},
  note         = {Accessed: 2026-10-22}
}

@misc{anthropicTokenSaving,
  author       = {{Anthropic}},
  title        = {Token-Saving Updates on the Anthropic API},
  year         = {2025},
  month        = mar,
  howpublished = {Anthropic},
  url          = {https://claude.com/resources/articles/token-saving-updates},
  note         = {Published March 13, 2025. Accessed: 2026-10-22}
}

@misc{anthropicPromptCaching,
  author       = {{Anthropic}},
  title        = {Prompt Caching with Claude},
  year         = {2025},
  month        = aug,
  howpublished = {Anthropic},
  url          = {https://claude.com/resources/articles/prompt-caching},
  note         = {Date displayed on the official page: August 14, 2025.
                  Accessed: 2026-10-22}
}

@misc{skhynix2026MemoryRack,
  author       = {{SK hynix}},
  title        = {{``Memory-Centric Server Systems Are the Future'':
                  SK hynix Presents Its Next-Generation AI Infrastructure
                  Vision at OCP Global Summit 2026}},
  year         = {2026},
  month        = oct,
  howpublished = {SK hynix Newsroom},
  url          = {https://news.skhynix.com/en/ocp-global-summit-2026/},
  note         = {Published October 16, 2026. Accessed: 2026-10-22}
}

@misc{micron2026MemoryTiers,
  author       = {{Micron Technology}},
  title        = {The Memory Wall, Part 3: Building Every Tier for Agentic {AI}},
  year         = {2026},
  howpublished = {Micron Blog, FMS 2026 series},
  url          = {https://www.micron.com/about/blog/storage/ai/the-memory-wall-part-3-building-every-tier-for-agentic-ai},
  note         = {Accessed: 2026-10-22}
}

@misc{nvidia2026ContextStorage,
  author       = {{NVIDIA}},
  title        = {{NVIDIA BlueField-4 Powers New Class of AI-Native
                  Storage Infrastructure for the Next Frontier of AI}},
  year         = {2026},
  month        = jan,
  howpublished = {NVIDIA Newsroom},
  url          = {https://nvidianews.nvidia.com/news/nvidia-bluefield-4-powers-new-class-of-ai-native-storage-infrastructure-for-the-next-frontier-of-ai},
  note         = {Published January 5, 2026. Accessed: 2026-10-22}
}

@misc{spdkInterruptMode,
  author       = {{SPDK Project}},
  title        = {Interrupt Mode},
  year         = {n.d.},
  howpublished = {Storage Performance Development Kit Documentation},
  url          = {https://spdk.io/doc/interrupt_mode.html},
  note         = {Accessed: 2026-10-22}
}

@misc{mooncakeSSDOffload,
  author       = {{Mooncake Project}},
  title        = {{SSD Offload Design}},
  year         = {2025},
  howpublished = {Mooncake Documentation},
  url          = {https://kvcache-ai.github.io/Mooncake/design/store/ssd-offload.html},
  note         = {Accessed: 2026-10-22}
}

@misc{swe-opus4.5,
  author       = {{SWE-agent Team}},
  title        = {mini-{SWE}-agent Documentation},
  year         = {2025},
  note         = {Accessed: 2026-09-04},
  howpublished = {\url{https://mini-swe-agent.com/latest/}}
}

@inproceedings{sglang_radixattention,
  author    = {Zheng, Lianmin and Yin, Liangsheng and Xie, Zhiqiang
               and Sun, Chuyue and Huang, Jeff and Yu, Cody Hao
               and Cao, Shiyi and Kozyrakis, Christos and Stoica, Ion
               and Gonzalez, Joseph E. and Barrett, Clark and Sheng, Ying},
  title     = {{SGLang}: Efficient Execution of Structured Language Model Programs},
  booktitle = {Advances in Neural Information Processing Systems},
  volume    = {37},
  year      = {2024},
  url       = {https://proceedings.neurips.cc/paper_files/paper/2024/hash/724be4472168f31ba1c9ac630f15dec8-Abstract-Conference.html}
}

@misc{xcenaPinMemory,
  author       = {{XCENA}},
  title        = {{InfiniteMemory} Host Commands ({PXL API})},
  year         = {2026},
  howpublished = {\url{https://xcena-dev.github.io/InfiniteMemory_docs/host-commands.html}},
  note         = {Accessed: 2026-10-25}
}

@misc{libibverbsPostSend,
  author       = {{Linux RDMA Project}},
  title        = {{ibv\_post\_send: Libibverbs Programmer's Manual}},
  year         = {2006},
  howpublished = {\url{https://github.com/linux-rdma/rdma-core/blob/master/libibverbs/man/ibv_post_send.3}},
  note         = {Accessed: October 26, 2026}
}

@manual{supremeRaidGuide,
  author = {{Graid Technology}},
  title  = {{SupremeRAID} Linux User Guide},
  year   = {2026},
  note   = {Version 2.0.0},
  url    = {https://docs.graidtech.com/sr/user-guide/linux/2.0.0/}
}

@misc{grattafiori2024llama3herdmodels,
      title={The Llama 3 Herd of Models}, 
      author={Aaron Grattafiori and Abhimanyu Dubey and Abhinav Jauhri and Abhinav Pandey and Abhishek Kadian and Ahmad Al-Dahle and Aiesha Letman and Akhil Mathur and Alan Schelten and Alex Vaughan and Amy Yang and Angela Fan and Anirudh Goyal and Anthony Hartshorn and Aobo Yang and Archi Mitra and Archie Sravankumar and Artem Korenev and Arthur Hinsvark and Arun Rao and Aston Zhang and Aurelien Rodriguez and Austen Gregerson and Ava Spataru and Baptiste Roziere and Bethany Biron and Binh Tang and Bobbie Chern and Charlotte Caucheteux and Chaya Nayak and Chloe Bi and Chris Marra and Chris McConnell and Christian Keller and Christophe Touret and Chunyang Wu and Corinne Wong and Cristian Canton Ferrer and Cyrus Nikolaidis and Damien Allonsius and Daniel Song and Danielle Pintz and Danny Livshits and Danny Wyatt and David Esiobu and Dhruv Choudhary and Dhruv Mahajan and Diego Garcia-Olano and Diego Perino and Dieuwke Hupkes and Egor Lakomkin and Ehab AlBadawy and Elina Lobanova and Emily Dinan and Eric Michael Smith and Filip Radenovic and Francisco Guzmán and Frank Zhang and Gabriel Synnaeve and Gabrielle Lee and Georgia Lewis Anderson and Govind Thattai and Graeme Nail and Gregoire Mialon and Guan Pang and Guillem Cucurell and Hailey Nguyen and Hannah Korevaar and Hu Xu and Hugo Touvron and Iliyan Zarov and Imanol Arrieta Ibarra and Isabel Kloumann and Ishan Misra and Ivan Evtimov and Jack Zhang and Jade Copet and Jaewon Lee and Jan Geffert and Jana Vranes and Jason Park and Jay Mahadeokar and Jeet Shah and Jelmer van der Linde and Jennifer Billock and Jenny Hong and Jenya Lee and Jeremy Fu and Jianfeng Chi and Jianyu Huang and Jiawen Liu and Jie Wang and Jiecao Yu and Joanna Bitton and Joe Spisak and Jongsoo Park and Joseph Rocca and Joshua Johnstun and Joshua Saxe and Junteng Jia and Kalyan Vasuden Alwala and Karthik Prasad and Kartikeya Upasani and Kate Plawiak and Ke Li and Kenneth Heafield and Kevin Stone and Khalid El-Arini and Krithika Iyer and Kshitiz Malik and Kuenley Chiu and Kunal Bhalla and Kushal Lakhotia and Lauren Rantala-Yeary and Laurens van der Maaten and Lawrence Chen and Liang Tan and Liz Jenkins and Louis Martin and Lovish Madaan and Lubo Malo and Lukas Blecher and Lukas Landzaat and Luke de Oliveira and Madeline Muzzi and Mahesh Pasupuleti and Mannat Singh and Manohar Paluri and Marcin Kardas and Maria Tsimpoukelli and Mathew Oldham and Mathieu Rita and Maya Pavlova and Melanie Kambadur and Mike Lewis and Min Si and Mitesh Kumar Singh and Mona Hassan and Naman Goyal and Narjes Torabi and Nikolay Bashlykov and Nikolay Bogoychev and Niladri Chatterji and Ning Zhang and Olivier Duchenne and Onur Çelebi and Patrick Alrassy and Pengchuan Zhang and Pengwei Li and Petar Vasic and Peter Weng and Prajjwal Bhargava and Pratik Dubal and Praveen Krishnan and Punit Singh Koura and Puxin Xu and Qing He and Qingxiao Dong and Ragavan Srinivasan and Raj Ganapathy and Ramon Calderer and Ricardo Silveira Cabral and Robert Stojnic and Roberta Raileanu and Rohan Maheswari and Rohit Girdhar and Rohit Patel and Romain Sauvestre and Ronnie Polidoro and Roshan Sumbaly and Ross Taylor and Ruan Silva and Rui Hou and Rui Wang and Saghar Hosseini and Sahana Chennabasappa and Sanjay Singh and Sean Bell and Seohyun Sonia Kim and Sergey Edunov and Shaoliang Nie and Sharan Narang and Sharath Raparthy and Sheng Shen and Shengye Wan and Shruti Bhosale and Shun Zhang and Simon Vandenhende and Soumya Batra and Spencer Whitman and Sten Sootla and Stephane Collot and Suchin Gururangan and Sydney Borodinsky and Tamar Herman and Tara Fowler and Tarek Sheasha and Thomas Georgiou and Thomas Scialom and Tobias Speckbacher and Todor Mihaylov and Tong Xiao and Ujjwal Karn and Vedanuj Goswami and Vibhor Gupta and Vignesh Ramanathan and Viktor Kerkez and Vincent Gonguet and Virginie Do and Vish Vogeti and Vítor Albiero and Vladan Petrovic and Weiwei Chu and Wenhan Xiong and Wenyin Fu and Whitney Meers and Xavier Martinet and Xiaodong Wang and Xiaofang Wang and Xiaoqing Ellen Tan and Xide Xia and Xinfeng Xie and Xuchao Jia and Xuewei Wang and Yaelle Goldschlag and Yashesh Gaur and Yasmine Babaei and Yi Wen and Yiwen Song and Yuchen Zhang and Yue Li and Yuning Mao and Zacharie Delpierre Coudert and Zheng Yan and Zhengxing Chen and Zoe Papakipos and Aaditya Singh and Aayushi Srivastava and Abha Jain and Adam Kelsey and Adam Shajnfeld and Adithya Gangidi and Adolfo Victoria and Ahuva Goldstand and Ajay Menon and Ajay Sharma and Alex Boesenberg and Alexei Baevski and Allie Feinstein and Amanda Kallet and Amit Sangani and Amos Teo and Anam Yunus and Andrei Lupu and Andres Alvarado and Andrew Caples and Andrew Gu and Andrew Ho and Andrew Poulton and Andrew Ryan and Ankit Ramchandani and Annie Dong and Annie Franco and Anuj Goyal and Aparajita Saraf and Arkabandhu Chowdhury and Ashley Gabriel and Ashwin Bharambe and Assaf Eisenman and Azadeh Yazdan and Beau James and Ben Maurer and Benjamin Leonhardi and Bernie Huang and Beth Loyd and Beto De Paola and Bhargavi Paranjape and Bing Liu and Bo Wu and Boyu Ni and Braden Hancock and Bram Wasti and Brandon Spence and Brani Stojkovic and Brian Gamido and Britt Montalvo and Carl Parker and Carly Burton and Catalina Mejia and Ce Liu and Changhan Wang and Changkyu Kim and Chao Zhou and Chester Hu and Ching-Hsiang Chu and Chris Cai and Chris Tindal and Christoph Feichtenhofer and Cynthia Gao and Damon Civin and Dana Beaty and Daniel Kreymer and Daniel Li and David Adkins and David Xu and Davide Testuggine and Delia David and Devi Parikh and Diana Liskovich and Didem Foss and Dingkang Wang and Duc Le and Dustin Holland and Edward Dowling and Eissa Jamil and Elaine Montgomery and Eleonora Presani and Emily Hahn and Emily Wood and Eric-Tuan Le and Erik Brinkman and Esteban Arcaute and Evan Dunbar and Evan Smothers and Fei Sun and Felix Kreuk and Feng Tian and Filippos Kokkinos and Firat Ozgenel and Francesco Caggioni and Frank Kanayet and Frank Seide and Gabriela Medina Florez and Gabriella Schwarz and Gada Badeer and Georgia Swee and Gil Halpern and Grant Herman and Grigory Sizov and Guangyi and Zhang and Guna Lakshminarayanan and Hakan Inan and Hamid Shojanazeri and Han Zou and Hannah Wang and Hanwen Zha and Haroun Habeeb and Harrison Rudolph and Helen Suk and Henry Aspegren and Hunter Goldman and Hongyuan Zhan and Ibrahim Damlaj and Igor Molybog and Igor Tufanov and Ilias Leontiadis and Irina-Elena Veliche and Itai Gat and Jake Weissman and James Geboski and James Kohli and Janice Lam and Japhet Asher and Jean-Baptiste Gaya and Jeff Marcus and Jeff Tang and Jennifer Chan and Jenny Zhen and Jeremy Reizenstein and Jeremy Teboul and Jessica Zhong and Jian Jin and Jingyi Yang and Joe Cummings and Jon Carvill and Jon Shepard and Jonathan McPhie and Jonathan Torres and Josh Ginsburg and Junjie Wang and Kai Wu and Kam Hou U and Karan Saxena and Kartikay Khandelwal and Katayoun Zand and Kathy Matosich and Kaushik Veeraraghavan and Kelly Michelena and Keqian Li and Kiran Jagadeesh and Kun Huang and Kunal Chawla and Kyle Huang and Lailin Chen and Lakshya Garg and Lavender A and Leandro Silva and Lee Bell and Lei Zhang and Liangpeng Guo and Licheng Yu and Liron Moshkovich and Luca Wehrstedt and Madian Khabsa and Manav Avalani and Manish Bhatt and Martynas Mankus and Matan Hasson and Matthew Lennie and Matthias Reso and Maxim Groshev and Maxim Naumov and Maya Lathi and Meghan Keneally and Miao Liu and Michael L. Seltzer and Michal Valko and Michelle Restrepo and Mihir Patel and Mik Vyatskov and Mikayel Samvelyan and Mike Clark and Mike Macey and Mike Wang and Miquel Jubert Hermoso and Mo Metanat and Mohammad Rastegari and Munish Bansal and Nandhini Santhanam and Natascha Parks and Natasha White and Navyata Bawa and Nayan Singhal and Nick Egebo and Nicolas Usunier and Nikhil Mehta and Nikolay Pavlovich Laptev and Ning Dong and Norman Cheng and Oleg Chernoguz and Olivia Hart and Omkar Salpekar and Ozlem Kalinli and Parkin Kent and Parth Parekh and Paul Saab and Pavan Balaji and Pedro Rittner and Philip Bontrager and Pierre Roux and Piotr Dollar and Polina Zvyagina and Prashant Ratanchandani and Pritish Yuvraj and Qian Liang and Rachad Alao and Rachel Rodriguez and Rafi Ayub and Raghotham Murthy and Raghu Nayani and Rahul Mitra and Rangaprabhu Parthasarathy and Raymond Li and Rebekkah Hogan and Robin Battey and Rocky Wang and Russ Howes and Ruty Rinott and Sachin Mehta and Sachin Siby and Sai Jayesh Bondu and Samyak Datta and Sara Chugh and Sara Hunt and Sargun Dhillon and Sasha Sidorov and Satadru Pan and Saurabh Mahajan and Saurabh Verma and Seiji Yamamoto and Sharadh Ramaswamy and Shaun Lindsay and Shaun Lindsay and Sheng Feng and Shenghao Lin and Shengxin Cindy Zha and Shishir Patil and Shiva Shankar and Shuqiang Zhang and Shuqiang Zhang and Sinong Wang and Sneha Agarwal and Soji Sajuyigbe and Soumith Chintala and Stephanie Max and Stephen Chen and Steve Kehoe and Steve Satterfield and Sudarshan Govindaprasad and Sumit Gupta and Summer Deng and Sungmin Cho and Sunny Virk and Suraj Subramanian and Sy Choudhury and Sydney Goldman and Tal Remez and Tamar Glaser and Tamara Best and Thilo Koehler and Thomas Robinson and Tianhe Li and Tianjun Zhang and Tim Matthews and Timothy Chou and Tzook Shaked and Varun Vontimitta and Victoria Ajayi and Victoria Montanez and Vijai Mohan and Vinay Satish Kumar and Vishal Mangla and Vlad Ionescu and Vlad Poenaru and Vlad Tiberiu Mihailescu and Vladimir Ivanov and Wei Li and Wenchen Wang and Wenwen Jiang and Wes Bouaziz and Will Constable and Xiaocheng Tang and Xiaojian Wu and Xiaolan Wang and Xilun Wu and Xinbo Gao and Yaniv Kleinman and Yanjun Chen and Ye Hu and Ye Jia and Ye Qi and Yenda Li and Yilin Zhang and Ying Zhang and Yossi Adi and Youngjin Nam and Yu and Wang and Yu Zhao and Yuchen Hao and Yundi Qian and Yunlu Li and Yuzi He and Zach Rait and Zachary DeVito and Zef Rosnbrick and Zhaoduo Wen and Zhenyu Yang and Zhiwei Zhao and Zhiyu Ma},
      year={2024},
      eprint={2407.21783},
      archivePrefix={arXiv},
      primaryClass={cs.AI},
      url={https://arxiv.org/abs/2407.21783}, 
}

@misc{qwen3coder30b,
  author = {{Qwen Team}},
  title  = {{Qwen3-Coder-30B-A3B-Instruct}},
  year   = {2025},
  url    = {https://huggingface.co/Qwen/Qwen3-Coder-30B-A3B-Instruct}
}

@inproceedings{yang2024sweagent, 
  title={{SWE}-agent: Agent-Computer Interfaces Enable Automated Software Engineering}, 
  author={John Yang and Carlos E Jimenez and Alexander Wettig and Kilian Lieret and Shunyu Yao and Karthik R Narasimhan and Ofir Press}, 
  booktitle={The Thirty-eighth Annual Conference on Neural Information Processing Systems}, 
  year={2024}, 
  url={https://arxiv.org/abs/2405.15793} 
}

@misc{sglangHiCache,
  author = {Zhiqiang Xie},
  title = {{SGLang HiCache}: Fast Hierarchical {KV} Caching
           with Your Favorite Storage Backends},
  year = {2025},
  howpublished = {LMSYS Org Blog},
  url = {https://www.lmsys.org/blog/2025-09-10-sglang-hicache/}
}

@misc{chung2026lmcxd,
  author = {Hyunsun Chung and Taewan Noh and Minji Kim and
            Joo-Young Hwang and Hong-Yeon Kim and Youngjae Kim},
  title = {Bridging {LLM} Serving and {CXL-SSDs} with
           Chunk-Aware {KV} Cache Management},
  year = {2026},
  eprint = {2609.26828},
  archivePrefix = {arXiv},
  primaryClass = {cs.AR},
  url = {https://arxiv.org/abs/2609.26828}
}

@misc{liu2025cxlspeckv,
  author = {Dong Liu and Yanxuan Yu},
  title = {{CXL-SpecKV}: A Disaggregated {FPGA} Speculative
           {KV-Cache} for Datacenter {LLM} Serving},
  year = {2025},
  eprint = {2512.11920},
  archivePrefix = {arXiv},
  primaryClass = {cs.AI},
  url = {https://arxiv.org/abs/2512.11920}
}

@misc{samsung9100pro2tb,
  author       = {{Samsung Electronics}},
  title        = {{Samsung 9100 PRO 2TB PCIe 5.0 NVMe SSD}},
  year         = {2026},
  howpublished = {Samsung US product listing},
  url          = {https://www.samsung.com/us/memory-storage/nvme-ssd/9100-pro-nvme-ssd-sku-mz-vap2t0b-am/},
  note         = {Model MZ-VAP2T0B/AM. Listed price: US\$679.99. Accessed: October 29, 2026}
}

 



\end{document}